\documentclass[letterpaper,titlepage,11pt]{article}
\usepackage{amsmath,amssymb,mathtools,bm}
\usepackage{physics}
\usepackage{cancel}
\usepackage{slashed}
\usepackage{mathrsfs}
\usepackage{color}
\usepackage[svgnames]{xcolor}
\usepackage{enumerate}
\usepackage{graphicx,booktabs,array}
\usepackage{tikz}
\usepackage{caption}
\usepackage[symbol]{footmisc}
\usepackage{enumitem}
\usepackage{empheq}
\usepackage{adjustbox}

\usepackage{tabularx,flafter,placeins}

\usepackage{multirow}
\usepackage{booktabs}

\usetikzlibrary{arrows.meta, positioning, calc, decorations.pathmorphing, shapes.geometric}
\usepackage{tikzsymbols}
\usepackage{fontawesome5}
\usepackage{pifont}
\usetikzlibrary{shadows}

\usepackage[numbers,sort&compress]{natbib}
\allowdisplaybreaks

\numberwithin{equation}{section}

\usepackage[
colorlinks=true,
linkcolor=DarkBlue,
anchorcolor=Black,
urlcolor=DarkRed,
filecolor=green,
citecolor=DarkRed,
linktoc=page,
pdfstartview=FitV,
pdftitle={Four questions for a frontier de Sitter vacuum},
pdfauthor={Omer Guleryuz},
pdfsubject={},
pdfkeywords={},
bookmarksopen=true
]{hyperref}

\usepackage[nameinlink,capitalise]{cleveref}

\newcommand{\Dc}{\mathcal D}
\newcommand{\Nc}{\mathcal N}
\newcommand{\Eg}{\mathcal E_g}
\newcommand{\lp}{\ell_{11}}
\newcommand{\repo}{\href{https://github.com/GuleryuzOmer/frontier-ds-four-questions}{\texttt{github.com/\allowbreak GuleryuzOmer/\allowbreak frontier-\allowbreak ds-\allowbreak four-\allowbreak questions}}}

\begin{document}

 \hypersetup{pageanchor=false}
 \begin{titlepage}
			
			\bigskip
			
			\begin{center}
				{\LARGE\bfseries Four questions for a frontier de Sitter vacuum}
				\\[10mm]
				\textbf{Omer Guleryuz}\\[5mm]
				\vskip 25pt

				{\em \hskip -.1truecm Department of Physics, Istanbul Technical University, \\
					Maslak 34469 Istanbul, Türkiye \vskip 5pt }

				{{\tt \href{mailto:omerguleryuz@itu.edu.tr}{omerguleryuz@itu.edu.tr}}
 
 }

			\end{center}
			
			\vspace{3ex}

			\begin{center}
				{\bfseries Abstract}
			\end{center}
\begin{quotation}
De Luca, Silverstein and Torroba recently proposed a metastable de Sitter vacuum of M theory with an explicit potential. We ask four questions about it. Is the vacuum isolated? It is not. We find de Sitter minima of this potential for 18,379 choices of the fluxes, certify each minimum by a computer-assisted proof, and prove that only finitely many choices are possible. A scaling law explains the size of this family and how small the vacuum energy can become. How much may the potential change? Every continuous correction below 900 parts per million of the local Casimir energy leaves a de Sitter minimum in a closed region around the vacuum. How does the vacuum decay? Topology does not protect the magnetic field on the $E_8$ wall, and a Wilson line lets it unwind through a bubble with an action of $8\times10^{17}$. The M5-branes that lead from the vacuum to other members of the family have actions near $10^{30}$, and the fastest of them removes eleven units of flux at once. Is the vacuum a counterexample to the de Sitter conjecture? It is a candidate, and we identify what has to be established first.
\end{quotation}
			
			\vfill
			
 \begin{center}{\flushleft{\today}}\end{center}
		\end{titlepage}
		\hypersetup{pageanchor=true}
		\setcounter{page}{1}
		\tableofcontents

\newpage

\section{Introduction}\label{sec:intro}

Whether string theory has de Sitter (dS) vacua is an open question. The de Sitter conjecture and its refinements~\cite{Obied:2018sgi,Garg:2018reu,Ooguri:2018wrx} assert that there are none. The constructions that have been proposed~\cite{Kachru:2003aw,Silverstein:2007ac,DeLuca:2021pej,McAllister:2024lnt} combine many ingredients whose corrections are hard to control~\cite{Danielsson:2018ztv,Dine:2020vmr}, and this makes them difficult to judge. De Luca, Silverstein and Torroba (DST) have recently proposed a `frontier' model, a metastable dS vacuum of M theory with an unusually explicit potential~\cite{DeLuca:2026kvb}. It depends on ten metric fields and six quantised fluxes, and apart from one lattice sum it is elementary. Questions that are usually discussed in general terms can be answered here by calculation. We ask four of them.

The vacuum results from two cancellations. The curvature of a twisted torus, the negative tension of four orientifold planes and the flux that the planes source cancel to better than one part in a million. Further flux, a magnetic field on an $E_8$ wall and a negative Casimir energy stabilise the remaining moduli, and these energies nearly cancel as well. The vacuum energy is a thousandth of the Casimir energy, which is itself about a thousandth of the curvature energy. The scales are nevertheless well separated. The momentum scale of the longest internal circle is $4\times10^4$ times the Hubble rate.

DST analyse one vacuum in detail. They also minimise the potential at three other values of one flux, and they name the exploration of the landscape as a target of future research~\cite[sections~5.5 and~6]{DeLuca:2026kvb}. We start from there.
\begin{enumerate}[leftmargin=1.6em,itemsep=2pt,parsep=0pt,topsep=4pt]
\item \emph{Is the vacuum isolated?} The potential depends on the six fluxes only through three integers and a twofold choice. We find dS minima at 18,379 values of these labels and certify each of them by a computer-assisted proof. Only finitely many values are possible, and a scaling law relates the minima to one another (section~\ref{sec:alone}).
\item \emph{How much may the potential change?} DST show that corrections below 405 parts per million (ppm) of the local Casimir energy preserve their vacuum, and they estimate that all corrections to it together amount to at most 279~ppm. We prove the first statement for 900~ppm, in a larger region around the vacuum, and extend the test to the whole family (section~\ref{sec:tolerance}).
\item \emph{How does the vacuum decay?} The magnetic field on the wall is stable against small fluctuations, but it can unwind through a bubble, and this is by far the fastest decay that we find. The M5-branes that lead to other members of the family are much slower. The tilt of the internal torus favours those that remove eleven or twelve units of flux at once, and the response of a single modulus decides between the two (section~\ref{sec:decay}).
\item \emph{Is the vacuum a counterexample to the de Sitter conjecture?} We determine what it would contradict and what has to be established first (section~\ref{sec:conjecture}).
\end{enumerate}

Two structures connect the answers. One is a perfect square, which the energies that stabilise the moduli form where the vacuum energy vanishes. It explains why the vacuum lies behind a low barrier. The other is the scaling law, by which a single calculation describes the whole family.

The finiteness theorem, the scaling law and the relations that follow from the equations of motion are derived analytically, and we have verified them in the proof assistant Lean~4~\cite{Moura:2021lean,mathlib:2020}. The existence of the minima, the tolerance of 900~ppm and an upper bound for the action of the bubble on the wall are proved with computer assistance, with all rounding errors enclosed. The other tolerances, the actions of the bubbles and the searches for further branches are numerical. All results refer to the homogeneous reference potential of ref.~\cite{DeLuca:2026kvb}. Whether its minima are vacua of M theory depends on assumptions that we discuss in section~\ref{sec:requirements}. The code, the tables and the proofs are public~\cite{Guleryuz:2026codeB}.

\section{The model and its two perfect squares}\label{sec:setup}

\subsection{The potential}\label{sec:potential}

DST compactify M theory on a quotient of a three-dimensional nilmanifold with twist $N=4$ times four circles. The quotient contains four OM5$^-$ planes, the orientifold planes of M theory with the negative M5 charge $-\frac12$~\cite{Dasgupta:1995zm,Witten:1995em}, and one Ho\v{r}ava--Witten $E_8$ wall~\cite{Horava:1996ma}. Fermions are antiperiodic under a half-translation along $(u,v,t,s,z)$, which breaks supersymmetry and makes the Casimir energy negative. The homogeneous metric has seven lengths, which we call $L_x$, $L_y$, $L_u$, $L_v$, $L_f$, $L_w$ and $L_z$ (they are $X,Y,U,V,F,W,Z$ in ref.~\cite{DeLuca:2026kvb}), and three shears $d_x$, $d_y$ and $d_w$. Two further fields can be eliminated. The exact part of the four-form flux is not quantised and adjusts to the metric, and a second amplitude $b$ of the wall field vanishes at every minimum with $V>0$ (appendix~\ref{app:finite}). The potential is then
\begin{equation}\label{eq:V}
V=\frac{M_4^2}{v}\Big[\tfrac14(a-\ell_B)^2+\tfrac14\ell_B^2\,(d_x^2+d_y^2+d_w^2)+E_1+E_2+E_g+E_{\rm wall}-D\Big] ,
\end{equation}
where $v$ is the internal volume relative to that of the DST minimum, and
\begin{gather}
a=\frac{4L_f}{L_xL_y} ,\qquad \ell_B=\frac{8q}{L_uL_vL_fL_z} ,\qquad q=(2\pi)^3\lp^3 ,\nonumber\\
E_1=\frac14\Big(\frac{q\,n_1}{L_xL_vL_wL_z}-\ell_Bd_wd_x\Big)^2 ,\qquad
E_2=\frac14\Big(\frac{q\,n_2}{L_yL_uL_wL_z}+\ell_Bd_wd_y\Big)^2 ,\nonumber\\
E_g=\frac14\Big(\frac{q\,G}{L_xL_yL_fL_z}-\ell_Bd_xd_y\Big)^2 ,\qquad
E_{\rm wall}=\frac{2q}{3L_zL_x^2L_u^2} ,\displaybreak[0]\nonumber\\
D=\frac{128\,\kappa_{11}^2\,\Gamma(\frac{11}2)}{\pi^{11/2}}\sum_{j\in(\mathbb Z+\frac12)^5}\frac1{|\lambda_j|^{11}} ,\label{eq:energies}\\
|\lambda_j|^2=L_u^2j_u^2+L_v^2j_v^2+L_z^2j_z^2+\big[L_f\big(j_t-\tfrac56j_s\big)+L_wd_wj_s\big]^2+L_w^2j_s^2 .\nonumber
\end{gather}
The first term in the bracket contains the large cancellation. It combines the curvature of the twist, $\frac14a^2$, the flux that the planes source, $\frac14\ell_B^2$, and the negative tension of the planes, $-\frac12a\ell_B$. The second term is the cost of a shear. The energies $E_1$, $E_2$ and $E_g$ belong to the bulk fluxes and $E_{\rm wall}$ to the magnetic field on the wall. The last term is the Casimir energy, a sum over closed loops of length $|\lambda_j|$ with half-integer windings. Here $2\kappa_{11}^2=(2\pi)^8\lp^9$. At the DST minimum the volume of the quotient is $\prod_iL_i/16=\kappa_{11}^2M_4^2$, which yields the reduced Planck mass $M_4\lp=1.93\times10^7$.

The six bulk flux coefficients $(p_1,p_2,p_1',p_2',p_3',g)$ of ref.~\cite{DeLuca:2026kvb} enter through
\begin{equation}\label{eq:fluxes}
n_i=p_i+\tfrac18\,p_i'\,p_3'\quad(i=1,2),\qquad G=g-\tfrac18\,p_1'p_2' ,
\end{equation}
where $G$ is called $g_{\rm eff}$ in ref.~\cite{DeLuca:2026kvb}, and through the tilt $\frac56=\frac18p_3'$ of the fibre in the last line of eq.~\eqref{eq:energies}. The DST vacuum has $n_1=n_2=\frac23$ and $g=G+2=79968$. We measure energies in units of the Casimir term in four dimensions,
\begin{equation}\label{eq:Dc}
\Dc=\frac{M_4^2D}{v} ,
\end{equation}
which is $6.96\times10^{-32}M_4^4$ at the DST minimum.

The energy of this minimum is $V=\mbox{$7.0188\times10^{-35}$}M_4^4$, or $1.01\times10^{-3}\Dc$. The lightest of its ten metric moduli has $m_{\min}^2=91.1\,H^2$, where $H^2=V/(3M_4^2)$ is the square of the Hubble rate. Two bulk axions and a Wilson line remain flat at this order~\cite{DeLuca:2026kvb}, and the $U(1)$ on the wall absorbs a third axion and becomes massive. Appendix~\ref{app:numerics} describes how we evaluate the potential.

\subsection{Two perfect squares}\label{sec:shares}

The first square in eq.~\eqref{eq:V} is built into the construction. A second one arises where the vacuum energy vanishes.

Consider the path on which the internal space grows and the first cancellation is preserved, with $L_x$ and $L_y$ proportional to $\varrho^{5/2}$ and the other lengths proportional to $\varrho$. If $d_x$ and $d_y$ scale as $\varrho^{-3/2}$ and $d_w$ is kept fixed, the potential consists of the three powers that DST identify~\cite[section~4]{DeLuca:2026kvb}, also in the presence of the shears. In terms of $x=\varrho^{-3}$,
\begin{equation}\label{eq:ray}
 V=x^6[A-Bx+C(G)x^2],\qquad C(G)=\frac{M_4^2}{4v}\Big(\frac{qG}{L_xL_yL_fL_z}-\ell_Bd_xd_y\Big)^2 ,
\end{equation}
where the coefficients refer to $x=1$. The first square, the $d_w^2$ term and the wall give $A$, the flux $G$ gives $C$, and all other terms, among them the Casimir energy, give $-B$. Suppose now that the minimum lies at $x=1$ and that its energy vanishes. The bracket then has a double zero, and
\begin{equation}\label{eq:square}
 V=C\,x^6(1-x)^2
\end{equation}
holds exactly on this path. The vacuum with $V=0$ is the double zero of a second perfect square. On the branch of the DST vacuum a larger flux $G$ lifts it to a dS minimum behind a barrier, and a smaller one lowers it to an anti-de Sitter (AdS) minimum.

Near the DST vacuum the ratio $D/a^2$ is $2\times10^{-4}$. To leading order in it the first square acts as the constraint $a=\ell_B$, and the shears can be neglected. The double zero requires $A=C$, which means $E_{\rm wall}=E_g$, and the variation of $L_x/L_y$ at fixed product gives $E_{\rm wall}+E_1=E_2$. Together with $V=0$ this yields
\begin{equation}\label{eq:shares}
 E_{\rm wall}=E_g=\tfrac13(D-2E_1),\qquad E_2=\tfrac13(D+E_1).
\end{equation}
At $n_1=n_2=\frac23$ the energy $E_1$ is negligible, and the wall, the flux $n_2$ and the flux $G$ balance the Casimir energy in almost equal shares.

The shape of the internal space obeys an exact relation. When all five short lengths grow together, the Casimir energy falls with their eleventh power, so that the logarithmic derivatives $m_i=-\partial\ln D/\partial\ln L_i$ with respect to the single lengths add up to eleven. At every stationary point, with all shears included, the equations for the fields combine to (appendix~\ref{app:relations})
\begin{equation}\label{eq:pressures}
 m_z=3-\frac{2V}{\Dc},\qquad m_u+m_v=4+\frac{8V}{\Dc},\qquad m_f+m_w=4-\frac{6V}{\Dc} .
\end{equation}
Where the vacuum energy vanishes, the eleven powers are divided as $3+4+4$ for all fluxes. The last relation has a simple origin. The planes extend along the two directions of the fibre. If the internal space is stretched along the planes and contracted across them, as by a constant warp factor of the planes, all classical energies in eq.~\eqref{eq:V} change by the same factor, and only the Casimir energy responds differently. This is why at a stationary point the Casimir energy alone determines the vacuum energy, $V=\frac16(4-m_f-m_w)\,\Dc$. The relations also imply that a dS minimum exists only if the half-translation shifts $u$, $v$, $z$ and at least one direction of the fibre~\cite{Guleryuz:2026codeB}. Along an unshifted circle the Casimir energy would fall too slowly.

Two consequences of the second square will be used throughout. The first concerns the barrier. Between the minimum and large volume the square~\eqref{eq:square} rises to no more than $3.7\times10^{-3}\Dc$, and the response of the shape lowers this value to $1.6\times10^{-3}\Dc$. A vacuum that results from such a cancellation lies behind a low barrier. The second concerns the flux. $G$ changes in steps of eight~\cite{DeLuca:2026kvb}, so that it consists of $\Nc=G/8\simeq10^4$ units. At a stationary point the fields drop out of the first derivative of the energy with respect to the flux, and one step costs about $2\Dc/(3\Nc)$, or $67$ ppm of $\Dc$. Fourteen steps lead from the DST vacuum to the first AdS minimum. In the second derivative, by contrast, the response of the fields dominates (section~\ref{sec:lag}).

\section{Is the vacuum isolated?}\label{sec:alone}

\subsection{The flux line of the DST vacuum}\label{sec:line}

\begin{figure}[t]\centering
\includegraphics[width=\textwidth]{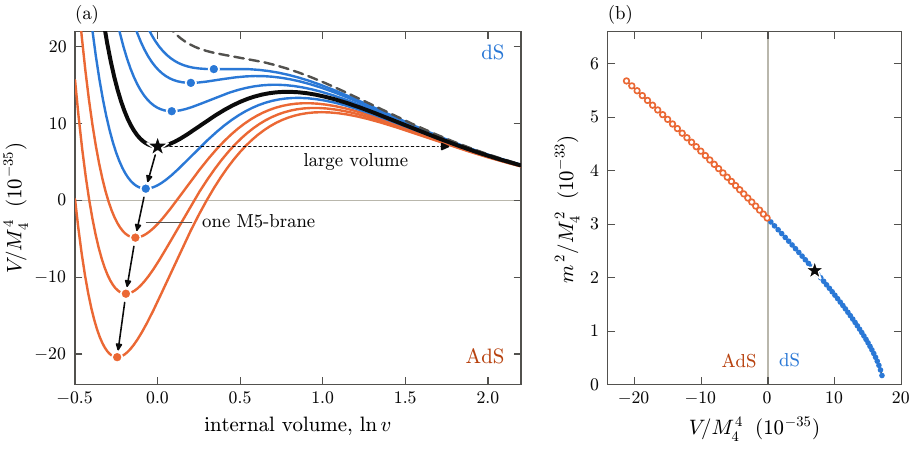}
\caption{(a) The potential at fixed volume, minimised in the other nine metric directions. From bottom to top $g=79616$, $79704$, $79792$, $79880$, $79968$ (black, the DST vacuum), $80056$, $80144$, $80200$ and $80280$ (dashed, without a minimum). The arrows show two of the decay channels of section~\ref{sec:decay}: jumps of eleven units of flux, each made by one M5-brane, and the escape to large volume. (b) The lightest metric mass at the 43 dS minima and at the first 32 AdS minima. The star marks the DST vacuum.}
\label{fig:potentials}
\end{figure}

If only $g$ changes, the vacua form a line. DST find that $V$ changes sign on it between $g=79856$ and $79864$~\cite{DeLuca:2026kvb}. We have followed the line to its ends (figure~\ref{fig:potentials}). An increase of $g$ lifts the minimum faster than the barrier, until the two merge. There are 43 dS minima, for $79864\le g\le80200$. The second square explains the order of magnitude of this number. At fixed shape the minimum and the barrier would merge after a relative change of $G$ by $\sqrt{49/48}-1\simeq1/96$, and the response of the shape reduces this interval to $0.44\%$. In the other direction the vacua continue into AdS space, down to $g=26320$. They are scale-separated without supersymmetry, like other recent AdS vacua of M theory~\cite{Aparici:2026qme}.

The spectrum is smooth at $V=0$. The masses are set by the energies that stabilise the moduli, and these change little when their sum passes through zero. The lightest metric modulus has the mass $m_{\min}^2=0.037\,\Dc/M_4^2$ there, or $m_{\min}\simeq136$ GeV. A small cosmological constant that results from a cancellation thus does not imply light metric moduli.

\subsection{The lattice of fluxes}\label{sec:fluxes}

We now include the other fluxes. DST construct two families~\cite[appendix~A.5]{DeLuca:2026kvb}. The conditions on the wall lead to the second one below, and the flux dual to a closed three-cycle leads from there to the first one. In the order $(p_1,p_2,p_1',p_2',p_3',g)$ they are
\begin{equation}\label{eq:classes}
 \begin{aligned}
 &(4,4,-4,-4,20/3,79968) &&\text{(odd)},\\
 &(0,0,0,0,20/3,4) &&\text{(even)},
 \end{aligned}
 \quad\pmod{8}
\end{equation}
with independent steps of eight in all entries. The potential depends only on the combinations~\eqref{eq:fluxes}. Put $n_i=\frac23l_i$. Then every pair of odd integers $l_1$, $l_2$ occurs in the first family, and every pair of even integers in the second. In the odd family $G$ is $6$ modulo eight if $l_1+l_2=2\bmod 4$, and $2$ otherwise. In the even family it is $4$. An even number of steps in $p_3'$ can be absorbed by integer shifts of $j_t$, but an odd number replaces the tilt $\frac56$ in eq.~\eqref{eq:energies} by $-\frac16$ and leads to a second Casimir energy. The potential is thus labelled by three integers and one of two tilts. Flux vectors with the same label are related by shears of the torus, and we count labels. The DST vacuum has $l_1=l_2=1$ and $G=79966$. A reversal of two of the three signs, with the corresponding shears, preserves the potential~\eqref{eq:V}. We therefore take $G>0$ and count $(l_1,l_2)$ and $(-l_1,-l_2)$ once.

\subsection{A scaling law}\label{sec:law}

Let $L_y$ and the five short lengths $L_u$, $L_v$, $L_f$, $L_w$ and $L_z$ grow in proportion to $\varrho$, and let $L_x$ grow in proportion to $\varrho^4$. Without shears $a$ and $\ell_B$ then both fall as $\varrho^{-4}$, and the first square keeps its zero. The Casimir energy and the energy of the wall fall as $\varrho^{-11}$. The three flux energies do the same if the fluxes change as well,
\begin{equation}\label{eq:rescale}
 n_1\to\varrho^{3/2}\,n_1,\qquad n_2\to\varrho^{-3/2}\,n_2,\qquad G\to\varrho^{3/2}\,G .
\end{equation}
All terms of the bracket in eq.~\eqref{eq:V} thus scale alike, with the exception of the first square. Its weight relative to the other terms is large, however, with $\ell_B^2/D\simeq5\times10^3$ at the DST vacuum. To leading order in $D/\ell_B^2$ it acts as the constraint $a=\ell_B$, and the weight of a constraint is irrelevant. The shears are of higher order as well. At leading order the rescaling is a symmetry. It maps vacua to vacua and multiplies their energies by $\varrho^{-21}$, where ten of these powers come from the volume.

\begin{figure}[t]\centering
\includegraphics[width=\textwidth]{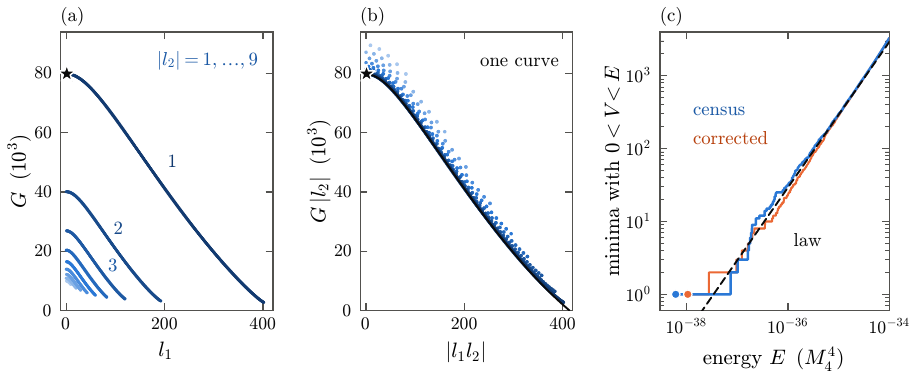}
\caption{The scaling law. (a) The value of $G$ at which the vacuum energy vanishes, for each of the 959 pairs $(l_1,l_2)$ with dS minima on the branch of the DST vacuum. The star marks the DST line. (b) The same points after the rescaling. The black curve is the solution of the leading-order equations, and the points move away from it as $l_2^2$ grows. (c) The number of dS minima with an energy below $E$ on this branch (blue) and after the known correction by the profile of the planes (orange). The dashed line is the law~\eqref{eq:density}, and the dots mark the smallest energies.}
\label{fig:family}
\end{figure}

The fluxes are quantised, and the rescaling does not preserve their lattice. What it implies is that on each branch of minima the energy depends on the three fluxes only in the form
\begin{equation}\label{eq:law}
 V_*(l_1,l_2,G)=|l_2|^{14}\,\mathcal V\big(l_1l_2,\,G\,|l_2|\big)+O\Big(\Dc\,\frac D{\ell_B^2}\Big) ,\qquad
 \frac D{\ell_B^2}\propto l_2^2 .
\end{equation}
Where $V_*$ vanishes, $G\,|l_2|$ is a function of $|l_1l_2|$, and the flux lines of all $l_2$ fall onto one curve (figure~\ref{fig:family}a,b). It starts at $G\,|l_2|=79{,}759$ for $l_1=0$ and ends at $|l_1l_2|=414$, where $G$ goes to zero. The corrections in eq.~\eqref{eq:law} shift its beginning by $0.1\%$ for $|l_2|=1$ and by $12\%$ for $|l_2|=9$. The law thus predicts the flux at which a line crosses $V=0$ and the number of its minima, but not the energy of a single vacuum near the crossing.

The curve can be given in closed form. The shares~\eqref{eq:shares} leave one number free, the part $\xi=E_1/D$ of the Casimir energy that the flux $n_1$ balances. The equations for $L_u/L_v$ and for $L_w$ then complete the relations~\eqref{eq:pressures} at $V=0$ (appendix~\ref{app:relations}),
\begin{equation}\label{eq:powers}
 (m_u,m_v,m_f,m_w,m_z)=\tfrac13\,(8-4\xi,\ 4+4\xi,\ 10-8\xi,\ 2+8\xi,\ 9),\qquad 0\le \xi\le\tfrac12 .
\end{equation}
The DST vacuum, with $2.675$, $1.333$, $3.322$, $0.672$ and $2.998$, lies close to $\xi=0$. As $\xi$ grows, the powers become more equal, and at $\xi=\frac12$ each pair shares its four powers evenly. The shares of the wall and of the flux $G$ vanish there, and the curve ends.

These powers can be read as an extremal principle. The product
\begin{equation}\label{eq:Phi}
 \Phi_\xi=D\,L_u^{m_u}L_v^{m_v}L_f^{m_f}L_w^{m_w}L_z^{m_z}
\end{equation}
does not depend on the size of the space, and eq.~\eqref{eq:powers} states that it is stationary under all changes of the five lengths at fixed tilt. On the branch of the DST vacuum the vacua are its local maxima. The condition $a=\ell_B$ and eq.~\eqref{eq:shares} then determine the fluxes,
\begin{equation}\label{eq:curve}
 G\,|n_2|=\frac{(1-2\xi)\sqrt{1+\xi}}{3\sqrt2}\,\left(\frac{\Phi_0}{q^3}\right)^{3/2},\qquad
 |n_1n_2|=2\sqrt{\frac{\xi(1+\xi)}3}\;\frac{\Phi_{1/2}}{q^3} ,
\end{equation}
where $\Phi_0$ and $\Phi_{1/2}$ are evaluated at the shape that maximises $\Phi_\xi$. At the beginning of the curve this is $\Phi_0$ itself, and at its end it is $\Phi_{1/2}$. The two numbers that delimit the family are thus local maxima of the Casimir energy of a tilted five-torus, weighted with powers of its lengths. In particular, the ten thousand units of flux, which make the energy steps small and the transitions by branes slow, are not an input but follow from $\Phi_0/q^3$.

Along the curve the fibre becomes less elongated, and its squared aspect ratio $R=(L_f/L_w)^2$ falls from $180$ to $36$. At $d_w=0$ the Casimir energy does not change if $L_f$ and $6L_w$ are exchanged, and the curve ends where the two are equal. In section~\ref{sec:branes} the ratio $R$ will determine which transition is the fastest.

\subsection{Finitely many fluxes admit a vacuum}\label{sec:finite}

The lattice of fluxes has infinitely many points, but only finitely many of them admit a dS vacuum of the reference potential. Let the coefficients of $E_{\rm wall}$ and $D$ in eq.~\eqref{eq:V} be fixed positive numbers. Then
\begin{itemize}[label=$\bullet$,leftmargin=1.6em,itemsep=1pt,parsep=0pt,topsep=4pt]
\item minima with $V>0$ exist for finitely many triples $(n_1,n_2,G)$, and always with $n_2\ne0$,
\item the fields of all these minima lie in one compact region,
\item their energies take finitely many values.
\end{itemize}
If there is a dS minimum at all, one of them therefore has the smallest energy. The number of isolated dS minima is finite as well, because the critical points of a real analytic potential form finitely many connected components in a compact region~\cite{Bierstone:1988}.

The scaling law indicates the reason. The energy of the wall drives the ratio $L_x/L_y$ to larger values, and only the flux $n_2$ opposes it. Hence $n_2$ cannot vanish. By eq.~\eqref{eq:rescale}, however, it is also the one flux that has to decrease when the space grows. All positive energies have to be balanced by the Casimir energy, and this falls off so quickly that
\begin{equation}\label{eq:holds}
 |n_2|\le\mathrm{const}\cdot\varrho_s^{-3/2}
\end{equation}
when the short circles have the size $\varrho_s$. Since $n_2$ is quantised, its smallest magnitude is $\frac23$. The size of the short circles is therefore bounded, and with it the other fluxes. These vacua are supported by a quantum effect, and in a large space it is too weak to balance even a single unit of flux. The proof uses the complete sum over the windings and makes no assumption on the shape. Appendix~\ref{app:finite} contains its main steps, and the first two statements have been verified in Lean for both tilts.

The AdS vacua of type IIA~\cite{DeWolfe:2005uu} behave differently. There the fluxes that have to be present are fixed by a tadpole and do not change under the rescaling, while a free flux grows with the volume, and the family is infinite. There can also be infinitely many dS vacua, with cosmological constants that accumulate at zero, for example in flux compactifications on products of spheres~\cite{Brown:2013fba}. That the number of flux vacua in string theory should be finite has been argued on general grounds~\cite{Acharya:2006zw,Hamada:2021yxy}, and for self-dual fluxes in type IIB and F theory it follows from Hodge theory~\cite{Bakker:2023xkt,Grimm:2023lrf}. In the present case there is no supersymmetry, and the reason is a quantum effect. The theorem depends on the form of the potential. A small correction that oscillates in powers of the lengths can produce infinitely many new minima, with energies that tend to zero~\cite{Guleryuz:2026codeB}.

\subsection{A census of the vacua}\label{sec:allfluxes}

The DST vacuum belongs to a large branch of solutions, which we followed by continuation from flux to flux. It reaches $l_1\simeq403$ at $l_2=1$ and $|l_2|\simeq9.6$ near $l_1=0$. Within these limits there are 959 pairs $(l_1,l_2)$ with 17,929 dS minima. We also searched for further branches. In the limit $D/\ell_B^2\to0$ a vacuum with $V=0$ is fixed by its shape, and we explored the space of shapes from random starting points (appendix~\ref{app:scan}). We found four branches, two for each tilt. Two of the three new ones contain another 99 and 351 dS minima. On the last one the windows for $G$ miss all allowed values. In all this gives $17{,}929+99+351=18{,}379$ dS minima.

Each of them has been certified. Around the numerical solution we take a small box in the ten fields and prove in ball arithmetic that it contains exactly one stationary point, that the Hessian is positive there, and that $V>0$. The intervals that enclose the energies do not overlap, so that no two of these minima are the same vacuum in different variables. There are thus \emph{at least} $18{,}379$ dS minima. That there are no others is supported by the searches, but it is not proved. (In type IIB complete lists of supersymmetric flux vacua have been constructed in explicit examples~\cite{Martinez-Pedrera:2012teo}, and a recent search has produced a million candidate dS vacua~\cite{Compagnin:2026pwm}.)

The scaling law explains this number. On a line with given $l_1$ and $l_2$ the minima fill a window in $G$ that begins at $V=0$ and ends where the minimum meets the barrier. After the rescaling its width $\Delta$ depends on $|l_1l_2|$ alone. The allowed values of $G$ and $l_1$ lie eight and two units apart. For the number of minima with a given $|l_2|$ this gives
\begin{equation}\label{eq:number}
 N(|l_2|)\simeq\frac{N_1}{l_2^2},\qquad N_1=\frac18\int_0^{414}\!{\rm d}|l_1l_2|\;\Delta(G|l_2|)\simeq1.23\times10^4 .
\end{equation}
The census has $12{,}219$ minima with $|l_2|=1$, $2{,}974$ with $|l_2|=2$ and $1{,}259$ with $|l_2|=3$. At every $|l_2|$ it falls short of the law by nearly the same number, between $109$ and $126$. This is what a relative correction proportional to $l_2^2$ gives, and it explains why the family ends. For $|l_2|=10$ the law predicts $123$ minima, about as many as the deficit, and there are none.

Not all of these minima are under the same control. On the new branches one circle has a length $L_w<10\,\lp$, and the potential is not reliable there. On the branch of the DST vacuum the field on the wall is unstable from the start at $124$ minima (section~\ref{sec:wallfield}), which leaves $17{,}805$. At all of these the scales remain well separated. The momentum scale of the longest circle is at least $1.9\times10^3$ times the Hubble rate and $380$ times the mass of the lightest modulus. Towards the end of the curve, however, the planes warp the internal space more strongly, and the homogeneous potential is less accurate. How many of the minima are as robust as the DST vacuum is the subject of section~\ref{sec:familytolerance}. Depending on the criterion, their number lies between one and several thousand. The first answer is therefore that the construction, if it is consistent, does not give a single vacuum but a landscape.

\subsection{Small vacuum energies}\label{sec:small}

A dS minimum cannot have a large energy. For all fluxes there is the exact bound
\begin{equation}\label{eq:share}
 0<V\le\tfrac1{48}\,\Dc
\end{equation}
(appendix~\ref{app:finite}), and in the census the ratio never exceeds $1/167$. We now ask how close to zero the energy can come. By eq.~\eqref{eq:shares} one step of $G$ near $V=0$ changes the energy by
\begin{equation}\label{eq:step}
 \Delta V\simeq\frac{16(1-2\xi)}{3\,G}\,\Dc ,
\end{equation}
which is $5.6\times10^{-36}M_4^4$ on the DST line. Smaller energies require further lines with different offsets, as in the mechanism of Bousso and Polchinski~\cite{Bousso:2000xa}. The value of $G$ at which the energy vanishes is not related to the lattice. If it lies at a random place between two allowed values, the expected number of minima below an energy $E$ is
\begin{equation}\label{eq:density}
 \langle N(0<V<E)\rangle\simeq E\sum_{l_1,l_2}\frac1{\Delta V}\simeq\frac E{3.4\times10^{-38}M_4^4} .
\end{equation}
Because of the factor $|l_2|^{14}$ the lines with $|l_2|=1$ dominate this sum. The census agrees with the law over many orders of magnitude (figure~\ref{fig:family}c). It contains $31$ minima below $10^{-36}M_4^4$ and $297$ below $10^{-35}M_4^4$, where the law gives $29$ and $292$. Its smallest energy is
\begin{equation}\label{eq:small}
 V\simeq6.1\times10^{-39}M_4^4\quad\text{at}\quad(l_1,l_2,G)=(101,-1,64466).
\end{equation}

This value itself has no physical significance. It is only $0.069$ ppm of the local $\Dc$, far below any realistic estimate of the neglected corrections. One of them is known well enough to be included. The planes warp the internal space, and the long wave of the warp factor along $x$ changes the Casimir energy by $-4.47$ ppm at the DST vacuum~\cite[eq.~(5.38)]{DeLuca:2026kvb}. If this term is added to the potential, the minimum~\eqref{eq:small} moves to $-7.0\times10^{-37}M_4^4$. In all, $464$ minima acquire a negative energy and $17$ disappear, and the smallest positive energy is then $1.06\times10^{-38}M_4^4$, at $(107,1,63090)$. The correction decides which fluxes give the smallest energies, but it hardly changes the density~\eqref{eq:density}, which depends only on $\Dc$ and $G$. The vacuum energy at a given flux is sensitive to small corrections, but the existence of members with a small vacuum energy is not.

The density is constant near $V=0$. The family thus does not contribute to the growth of the number of vacua with the inverse cutoff that is expected in the landscape as a whole~\cite{Baykara:2025nnc}, and it does not reach the observed cosmological constant. The energy~\eqref{eq:small} is 82 orders of magnitude larger, and by eq.~\eqref{eq:density} nothing much smaller can be expected. This would require more independent fluxes, and a second problem would remain. The lightest metric modulus of the DST vacuum has a mass of $112$ GeV, and a scalar of this mass with couplings of gravitational strength decays long after nucleosynthesis~\cite{Banks:1993en,deCarlos:1993wie}.

\section{How much may the potential change?}\label{sec:tolerance}

How far the energies that stabilise the vacuum may shift depends on what is known about the shift. We first assume nothing but its size, for the DST vacuum and then for the whole family. In the last part of the section we also assume its form.

\subsection{Corrections of any form}\label{sec:anyform}

A small correction can have a large derivative. If only its size is known, nothing can be said about forces. DST therefore compare energies. Near their vacuum they find room for corrections up to 405 ppm of the local Casimir energy, and under their assumptions they estimate that the corrections stay below 279 ppm~\cite[sections~5.3--5.6]{DeLuca:2026kvb}.

The comparison works as follows. Put $W_\pm=V\pm\varepsilon\Dc$, and let $K$ be a compact region that contains the vacuum $m_0$. It is enough to find \emph{one} point $p$ inside with
\begin{equation}\label{eq:anyform}
 \min_K W_->0,\qquad \min_{\partial K} W_-> W_+(p).
\end{equation}
Every continuous $\delta V$ with $|\delta V|\le\varepsilon\Dc$ on $K$ then leaves a potential $V+\delta V$ that is positive on $K$ and higher on the boundary than at $p$. Its minimum lies inside. The trial point $p$ can be chosen freely, and the original vacuum is not the best choice. Let $m_\pm$ be the nearby minima of $W_\pm$. If $p$ moves from $m_0$ to $m_+$, the right hand side of eq.~\eqref{eq:anyform} decreases. This is an effect of second order in $\varepsilon$, but the light modulus makes it appreciable. At 900 ppm the saddle of $W_-$ lies 35 ppm of $\Dc(m_0)$ \emph{below} $W_+(m_0)$, so that $m_0$ fails as a trial point, and 51 ppm \emph{above} $W_+(m_+)$, so that $m_+$ succeeds.

We prove both inequalities on closed cylinders around the vacuum, which include the wall amplitude and the periodic angles. We cut each cylinder into about 130 slabs, expand the potential on every one of them and enclose the remainders of the series, the infinitely many windings that are left out and all rounding errors by rigorous bounds (appendix~\ref{app:tolerance}). The proof succeeds at
\begin{equation}\label{eq:ppm}
 \varepsilon=900\ \text{ppm (DST)},\qquad
 \varepsilon=950\ \text{ppm}\ \text{for}\ (l_1,l_2,G)=(65,1,72326) .
\end{equation}
For the DST vacuum the new value is more than twice the old one and three times the estimate of 279 ppm. This estimate was made for a smaller region. If it is rescaled with the size of the internal space by power counting, as in section~\ref{sec:familytolerance}, it stays below 450 ppm on the whole cylinder. The range of the wall amplitude matters as well. For $|b|\le0.50$ the statement still holds, but for $|b|\le0.43$ a smooth correction within the same bound can remove every minimum from the interior of the region~\cite{Guleryuz:2026codeB}.

\subsection{The tolerance of the family}\label{sec:familytolerance}

\begin{figure}[t]\centering
\includegraphics[width=\textwidth]{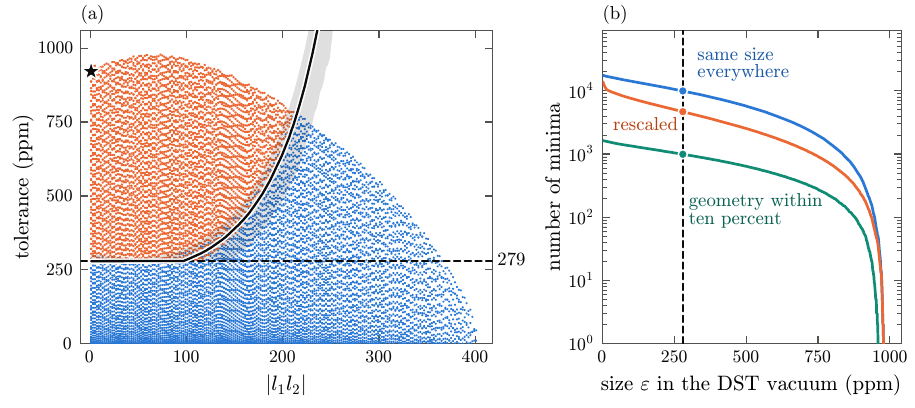}
\caption{Corrections of any form in the family. (a) The tolerance of the 12,219 minima with $|l_2|=1$, in parts per million of the local Casimir energy. The star marks the DST vacuum. The dashed line is the size that DST estimate for all corrections to their vacuum. The solid line and the grey band are the median and the range of this estimate at each $l_1$ after the rescaling by power counting, and the orange minima tolerate it. (b) The number of minima that have $m^2>0$ for the charged mode of section~\ref{sec:wallfield} and tolerate the corrections, if these have the size $\varepsilon$ in the DST vacuum: with the same size everywhere (blue), with the rescaled size (orange), and with the rescaled size and a geometry within ten percent of that of the DST vacuum (green).}
\label{fig:tolerance}
\end{figure}

The same question can be asked for every member of the census. A complete proof needs a region for each of them, but a local form of the test needs only three stationary points. Let $s_-$ be the saddle of $W_-$ towards large volume. We call the largest $\varepsilon$ up to which
\begin{equation}\label{eq:local}
 W_-(m_-)>0\qquad\text{and}\qquad W_-(s_-)>W_+(m_+)
\end{equation}
hold the \emph{tolerance} of a vacuum. For the DST vacuum it is $922$ ppm, and the proof above reaches $98\%$ of this value. Figure~\ref{fig:tolerance}a shows the tolerance for the members with $|l_2|=1$. On each flux line it vanishes at both ends, with a maximum in between. By the second square the height of the barrier is proportional to $E_g=\frac13(1-2\xi)D$, so that these maxima decline towards the end of the curve in figure~\ref{fig:family}b. The largest value in the family is $979$ ppm, and only 241 members exceed the $922$ ppm of the DST vacuum.

The tolerance has to be compared with the size of the corrections. DST estimated the $279$ ppm for their vacuum alone. In many of the others the internal space is smaller, and the corrections are larger. Relative to the one-loop Casimir energy, a further graviton loop grows with the ninth power of the inverse size, and a further gauge loop on the wall with the sixth~\cite[section~5.5]{DeLuca:2026kvb}. We take the steeper of the two powers and multiply the complete estimate by $(\lambda_0/\lambda)^9$ wherever the shortest antiperiodic loop has a length $\lambda$ below its value $\lambda_0$ in the DST vacuum. This excludes all members with $|l_2|\ge2$. Among those with $|l_2|=1$ the tolerance exceeds the rescaled estimate at 4,688 minima. Variants of this prescription, with a lower power, with additional factors for the curvature, the field on the wall and the warp factor, or with an estimate that is twice as large, lead to numbers between 2,098 and 5,779.

For a stricter comparison we require in addition that the geometry as a whole is close to that of the DST vacuum. The shortest loop and the lengths $L_u$, $L_v$ and $L_z$ transverse to the planes have to be at least $0.9$ times as large as there, and the curvature $\ell_B$, the field strength $1/(L_xL_u)$ and the relative energy shift by the warp factor at most $1/0.9$ times. This holds at 992 of the 4,688 minima (table~\ref{tab:family}). By this test the DST vacuum is one of about a thousand vacua, and perhaps of several thousand, that withstand the expected corrections.

\begin{table}[tb]\centering\small
\begin{tabular}{@{}lr@{}}\toprule
dS minima of the reference potential, certified & $18{,}379$\\
\quad on the branch of the DST vacuum & $17{,}929$\\
\quad\quad with $m^2>0$ for the charged mode on the wall, eq.~\eqref{eq:charged} & $17{,}805$\\
\quad\quad\quad with a tolerance above $279$ ppm & $9{,}979$\\
\quad\quad\quad\quad with a tolerance above the estimate rescaled by power counting & $4{,}688$\\
\quad\quad\quad\quad\quad with a geometry within ten percent of that of the DST vacuum & $992$\\\bottomrule
\end{tabular}
\caption{The family in numbers. Each line adds a condition to the previous one.}
\label{tab:family}
\end{table}

The test is local. It presupposes that no other part of the boundary is lower than the saddle $s_-$. We have therefore carried out the complete proof for two samples. The first consists of the most tolerant members of 27 flux lines, at the 405 ppm of DST. (Two of these members fail the test of the charged mode.) The second consists of 24 members drawn at random from those of the 4,688 whose tolerance exceeds the rescaled estimate by at least five percent, and here the estimate was evaluated point by point over the whole region. The proof succeeds in all cases.

\subsection{Corrections of known form}\label{sec:knownform}

If the form of a correction is known, we need not compare energies but can follow the minimum until it is lost. DST do this for two higher-derivative terms, and they remark that a change of the flux could compensate a shift of the energy~\cite[sections~5.5 and~5.6]{DeLuca:2026kvb}. We have pursued both ideas on the DST line for eight corrections~\cite{Guleryuz:2026codeB}. They change one of the main energies or add a constant or a power of the curvature or of the inverse size.

At the published flux the dS minimum is lost when a correction removes $0.7$--$1.0\times10^{-3}\Dc$ at the DST point, which brings $V$ to zero, or adds $2.0$--$2.8\times10^{-3}\Dc$, which lifts the minimum to the barrier. These limits hardly depend on the form of the correction. If the flux may take another value, the form becomes decisive. One step of flux is worth $67$ ppm of $\Dc$, so that a shift by half a percent of $\Dc$ is compensated by about 75 steps. If $G$ is treated as continuous, the last vacuum of the line is lost only when the correction upsets the balance of forces. A constant term has to remove $0.8\%$ of $\Dc$, the square of the curvature $4\%$, and the coefficient of the Casimir energy can change by more than half in either direction. Only terms that grow very steeply when the internal space shrinks leave little room, such as the fourth power of the curvature with $0.2\%$. Examples with allowed fluxes reach more than $99\%$ of each limit.

The tension of the planes is the most instructive example. Its energy is $-2473\,\Dc$. At fixed flux a fractional increase of $3.8\times10^{-7}$ brings $V$ to zero, and a decrease of $8.4\times10^{-7}$ removes the barrier. For the line as a whole the sensitivity is about sixty times lower, and the last dS minimum survives up to an increase of $24$ ppm. What remains is the sensitivity to a quantity that the construction itself fixes.

The second answer is thus twofold. At its flux the DST vacuum tolerates nearly one part in a thousand of the Casimir energy, whatever the form of the correction. If the form is known and the flux may change, the line as a whole often tolerates much more.

\section{How does the vacuum decay?}\label{sec:decay}

A metastable vacuum decays by the nucleation of bubbles, at a rate $A\,e^{-B}$ per unit volume. Table~\ref{tab:channels} lists the exponents $B$ that we find. In the fastest channel the magnetic field on the wall unwinds. In the others the vacuum gives up some units of flux through an M5-brane and passes to another member of the family, or it escapes to large volume.

\begin{table}[tb]\centering\small
\begin{tabular}{@{}lll@{}}\toprule
Channel & Exponent $B$ & Remarks\\\midrule
Magnetic field on the wall & $8.07\times10^{17}$ & unwinds through a Wilson line (section~\ref{sec:wallfield})\\
M5-brane, 11 units, $g\to79880$ & $8.638\times10^{29}$ & fastest of the branes (section~\ref{sec:branes})\\
M5-brane, 12 units, $g\to79872$ & $8.695\times10^{29}$ & cancels the rational tilt\\
M5-brane, 14 units, $g\to79856$ & $1.23\times10^{30}$ & first AdS minimum\\
M5-brane, 1 unit, $g\to79960$ & $2.53\times10^{30}$ & smallest step\\
Large volume, Coleman--De Luccia & $1.568\times10^{36}$ & over the barrier (section~\ref{sec:others})\\\bottomrule
\end{tabular}
\caption{Exponents for the decay of the DST vacuum in the reference theory. The digits give the accuracy of the calculation and not the size of the corrections to the theory. If these changed the energy that the brane with eleven units releases by $279$ ppm of $\Dc$, its exponent would change by a factor between $0.4$ and $4.3$. The comparison of eleven and twelve units is less sensitive (appendix~\ref{app:membranes}).}
\label{tab:channels}
\end{table}

\subsection{The magnetic field on the \texorpdfstring{$E_8$}{E8} wall}\label{sec:wallfield}

The magnetic field on the $E_8$ wall balances a third of the Casimir energy, so that the stability of the vacuum depends on it. In coordinates of unit period it is $F=2\pi V_m\,\mathrm dx\wedge\mathrm du$, with $V_m=\frac13\,\mathrm{diag}(1,1,-2)$ in an $SU(3)$ subgroup of $E_8$. The characteristic class of the bundle vanishes~\cite[appendix~A.1]{DeLuca:2026kvb}, and an $E_8$ bundle over the wall has no other invariant~\cite{Witten:1985bt}. Topology therefore does not protect the field. On a torus without the quotient it would even be unstable. The spin of a charged vector lowers its energy in a magnetic field, and the lowest mode has a negative mass squared~\cite{Nielsen:1978rm}. Magnetic fields in the extra dimensions often relax in this way, until only the part that topology protects is left~\cite{Alfaro:2006is,Burgess:2008az,Buchmuller:2020nnl}. Bachas proposed to project the tachyon out by a reflection~\cite{Bachas:1995ik}, and the present construction uses this idea. The quotient is generated by glides, which combine reflections with shifts by half a period. One of them reflects $x$ and $u$, and the lowest mode is odd under this reflection~\cite[section~5.4]{DeLuca:2026kvb}.

The same glide, however, shifts $y$ by half a period. The mode survives if it carries an odd number of units of momentum along $y$, and only this momentum keeps it massive,
\begin{equation}\label{eq:charged}
 m^2=\Big(\frac{2\pi}{L_y}\Big)^2\Big(1-\frac\chi\pi\Big)^2-\frac{4\pi}{3L_xL_u} .
\end{equation}
In the vacuum $\chi=0$, and the first term is $43$ times the second. The situation resembles that of a D-brane wrapped on an orbifolded circle, where the tachyon with momentum becomes dangerous when the circle is too long~\cite{Sen:1998tt,Sen:1998ex}. Here the circle need not change. The angle $\chi$ in eq.~\eqref{eq:charged} is a Wilson line along $y$ in the direction of $V_m$. The quotient allows it if it varies along $x$ and vanishes at $x=L_x/4$. It costs little energy, because $y$ is a long circle, and it compensates the momentum. In other magnetic compactifications Wilson lines serve to remove the tachyon~\cite{Buchmuller:2020nnl}. Here one of them brings it back. For the profile $\chi=0.85\,\pi\cos(2\pi x/L_x)$, which costs $1.6\%$ of the energy of the magnetic field, the charged mode is already tachyonic. It then condenses, and the magnetic field unwinds.

\begin{figure}[t]\centering
\includegraphics[width=\textwidth]{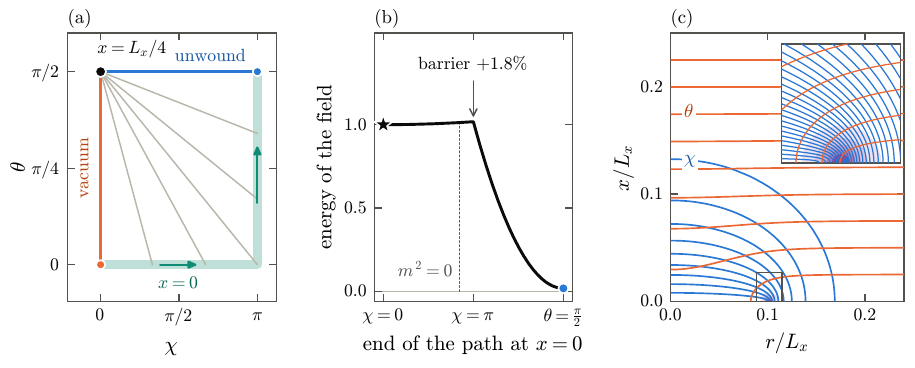}
\caption{How the field on the wall unwinds. (a) The field is a path in the plane of the two Wilson lines. Its end at $x=L_x/4$ is fixed (black dot), and the quotient allows the end at $x=0$ to lie anywhere on the green line. The energy is the squared length of the path, where the horizontal direction counts with the small factor $(3L_u/L_y)^2=0.0045$. The vacuum is the vertical path (orange). When its lower end moves around the corner, the path turns into the horizontal one (blue). (b) The energy on this way in units of the original one. At the dotted line the mass~\eqref{eq:charged} vanishes. (c) The bubble, from the solution of the field equations. The lines of equal $\theta$ (orange) and of equal $\chi$ (blue) are spaced by a tenth of $\pi/2$ and of $\pi$. The inset enlarges the edge, where the two families of lines are orthogonal. The charged field is present only in the shaded core.}
\label{fig:wall}
\end{figure}

Figure~\ref{fig:wall}a shows the complete process. Let $\theta$ be the Wilson line along $u$, which grows from $0$ at $x=0$ to $\pi/2$ at $x=L_x/4$ and in this way produces the magnetic field. The field on the wall is then a path in the plane of the two angles. One end of the path is fixed. The other end may move on a line with a corner, and beyond the corner the length of the path decreases steadily, until the magnetic field has disappeared. Only the gradient of $\chi$ is left, with $4(3L_u/L_y)^2=1.8\%$ of the original energy, and the barrier is equally small.

The critical bubble is centred at $x=0$ and has the radius $\frac92(L_u/L_y)L_x=0.10\,L_x$, which is so small that the metric and the bulk fields hardly react to it. Away from its edge both angles obey Laplace's equation in $x$ and the four dimensions of spacetime. If the edge is treated as sharp, the action follows in closed form. With $\mathcal W=M_4^2E_{\rm wall}/v$, the energy density of the field in four dimensions, it is at $v=1$
\begin{equation}\label{eq:Bwall}
 B_0=\frac{36\pi}5\Big(\frac{3L_u}{L_y}\Big)^5\,\mathcal W L_x^4 .
\end{equation}
In reality the charged field rounds off the edge in a core of about $3\%$ of the radius. To determine its effect we have solved the field equations of the $SU(2)$ theory that contains the two angles and the charged mode (figure~\ref{fig:wall}c and appendix~\ref{app:wall}). In this theory the solution has one negative mode, as a decay requires~\cite{Coleman:1977py,Callan:1977pt}, and the exponent is
\begin{equation}\label{eq:Bfull}
 B=8.07\times10^{17} .
\end{equation}
It exceeds eq.~\eqref{eq:Bwall} by $1.4\%$, almost entirely because of the finite interval in $x$. The core changes the action by as little as $0.04\%$. The reason is self-duality. At the critical radius the singular parts of the two angles at the edge have equal coefficients, so that the field is self-dual there, and the energy of a self-dual field is fixed by its values on the boundary.

Two further calculations support this number. The only other component of the gauge field that the bubble sources points along the twisted fibre, and we estimate that its response lowers the action by $0.06\%$. The order of magnitude does not even require the solution. The maximum of the action along any continuous path from the vacuum to a configuration of smaller action is an upper bound for the barrier, and an explicit path, on which all integrals can be evaluated exactly, gives $B<8.14\times10^{17}$ (appendix~\ref{app:wall}).

The outcome of this decay also differs from that of the others. Since the bundle is trivial, the remaining $1.8\%$ of the energy can be released, too. Because of the twist, a gauge field along the fibre contributes to the same component of the field strength as the gradient of $\chi$ and can cancel it~\cite{Marchesano:2014mla}. The connection on the wall then becomes flat. On the way the Chern--Simons term of the wall replaces $G$ by $G-12$ in the potential, and at fixed metric there is no further barrier. The Casimir energy has now lost one of its three counterweights, the energy has fallen to $-0.33\,\Dc$, and the internal space begins to shrink. To leading order in $D/\ell_B^2$ there are no dS vacua without the field on the wall. The flux $n_1$ can, however, take its place, since both of them act against $n_2$. At $96\%$ of the members the potential retains an AdS minimum, with $-0.106<V/\Dc<0$, and at a further $1\%$ another one, whose circle $L_w$ is too short for the potential to be reliable. The DST vacuum belongs to neither group. For its fluxes we find no minimum, and thus nothing within the reference potential that would stop the contraction. A brane leads to another member of the family, but the unwinding of the field leads out of the set of dS vacua.

\subsection{M5-branes with eleven units of flux}\label{sec:branes}

\begin{figure}[t]\centering
\includegraphics[width=\textwidth]{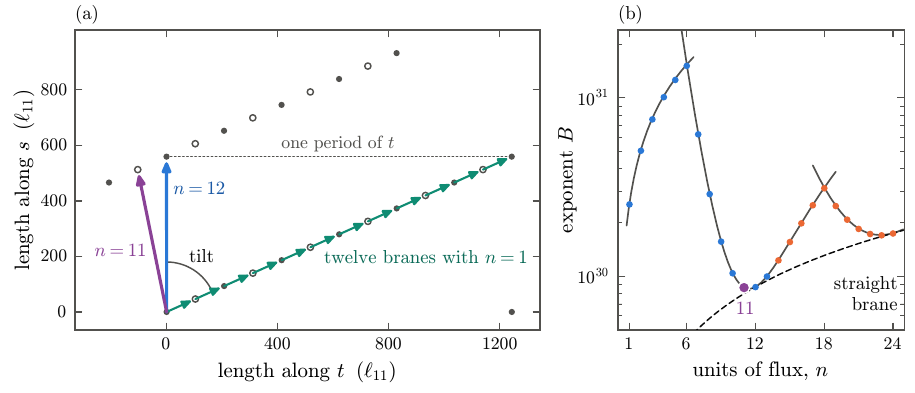}
\caption{(a) The fibre, drawn to scale. Filled dots are its periods, and open dots become periods together with half a turn in $u$ and $v$. Twelve branes with one unit each and one brane with twelve units carry the same $g$ charge. The arc marks the tilt of a brane with one unit. The tension is proportional to the length of the path and the charge to its height. (b) Actions for jumps to dS vacua (blue) and AdS vacua (orange), with the lowest one in purple. The curves show eq.~\eqref{eq:B} for $j=0$, $1$ and $2$, and the dashed line uses the tension of a straight brane.}
\label{fig:branes}
\end{figure}

The branes do not affect the lifetime, but they connect the members of the family. An M5-brane that wraps an internal three-cycle is a membrane in four dimensions, and the flux changes across it. DST identify a cycle that changes $g$ by eight~\cite{DeLuca:2026kvb}. It is the first member of a larger set. At $z=1/4$ the fibre has the periods $e_u$, $e_v$, $e_t$, $e_s$ and, because of the half-translation, also $d'=(e_u+e_v+e_t+e_s)/2$. A brane on
\begin{equation}\label{eq:cycles}
 C_{n,j}=e_u\wedge e_v\wedge(n\,d'-j\,e_t),\qquad n\in\mathbb Z_{>0},\quad j\in\mathbb Z ,
\end{equation}
lowers $g$ by $8n$ and leaves the other five coefficients fixed. (We assume that these cycles, like that of DST with $n=1$ and $j=0$, can carry a brane, whose two-form absorbs the pull-back of the three-form potential. For common factors of $n$ and $j$ we use the additive tension of a stack.) The flux fixes the winding of the brane around $s$ and leaves the winding around $t$ free. This freedom matters because the fibre is tilted. In an orthonormal frame the $(t,s)$ components of the winding are $(nL_w/2)(z_{n,j},1)$, and the tension in four dimensions becomes
\begin{equation}\label{eq:sigma}
 z_{n,j}=\frac{L_f}{L_w}\Big(\frac16-\frac{2j}{n}\Big)+d_w,\qquad
 \sigma_{n,j}=\sigma_{0,n}\sqrt{1+z_{n,j}^2},\qquad
 \sigma_{0,n}=\frac{nL_uL_vL_w}{2(2\pi)^5\lp^6 v^{3/2}} .
\end{equation}
Here $\sigma_{0,n}$ is the tension of a brane that runs straight along $s$. One with a single unit has to follow the tilt, and this makes it $2.4$ times as heavy (figure~\ref{fig:branes}a). At zero shear the first straight brane winds five times around $t$ and six times around $s$ and carries twelve units.

The straight direction is singled out by the charge as well. With $A_g=q/(L_xL_yL_fL_z)$ and $\Eg^{(0)}=M_4^2(A_gG)^2/(4v)$, the part of the energy that is quadratic in $G$, the volume of the quotient gives for all values of the lengths
\begin{equation}\label{eq:charge}
 \sigma_{0,n}=(n/\Nc)M_4\sqrt{\Eg^{(0)}} .
\end{equation}
For massless moduli this would mean that the flux $g$ causes no force between straight branes~\cite{Lanza:2020qmt}. Tilted ones are heavier. Similar costs of winding occur in compactifications in which the lattice form of the weak gravity conjecture fails~\cite{Etheredge:2025rkn}.

For a thin wall in flat space $B=27\pi^2\sigma^4/[2(\Delta V)^3]$~\cite{Coleman:1980aw,Parke:1982pm,Brown:1988kg}. Suppose first that the fields do not move at all. The quadratic flux term then releases $2n\,\Eg^{(0)}/\Nc$ for $n\ll\Nc$, and we obtain
\begin{equation}\label{eq:B}
 B_{n,j}\simeq \frac{27\pi^2}{16}\frac{M_4^4}{\Nc\Eg^{(0)}}\,f(n,j),
 \qquad f(n,j)=n(1+z_{n,j}^2)^2 .
\end{equation}
The factor $f$ counts one for each unit of flux and grows with every deviation from the straight direction. At zero shear its minimum can be found for \emph{any} squared aspect ratio $R=(L_f/L_w)^2$, and only one, eleven and twelve units occur. For them $f$ is $(1+R/36)^2$, $11(1+R/4356)^2$ and $12$, so that the optimal charge changes from one to eleven and then to twelve at
\begin{equation}\label{eq:cross}
 R_-=\frac{\sqrt{11}-1}{1/36-\sqrt{11}/4356}\simeq85.75,\qquad
 R_+=4356\big(\sqrt{12/11}-1\big)\simeq193.69 .
\end{equation}
On a moderately elongated torus the tilt contributes little, and a single unit has the lowest action. On a very elongated one any tilt raises $f$ strongly, and the straight brane with twelve units is preferred. In between, eleven units with a small tilt are optimal. The DST vacuum, with $R=177.88$, lies in this window, where $f$ is $11.917$ for eleven units and $12$ for twelve. Transitions with many units are known from landscapes with many fluxes~\cite{Brown:2010mg,Halverson:2026vru}, where a single brane can run diagonally across a torus and change several fluxes at once. Here only one flux changes.

\subsection{The response of the lightest modulus}\label{sec:lag}

The estimate of the last section keeps all fields at rest. This has to be justified. In flux landscapes the energy that a decay releases is often identified with the difference of the two vacuum energies~\cite{deAlwis:2013gka}, or a change of the internal size is neglected~\cite{Blanco-Pillado:2009lan}. The daughter, however, is a vacuum only after its fields have settled, and this changes the energy considerably. At fixed fields the energy is a convex function of the flux, with $k=V_{GG}>0$. Along a branch of dS minima $y_*(G)$ with positive Hessian $\mathcal H=V_{yy}$, and with $u=V_{yG}$, we find
\begin{equation}\label{eq:response}
 V_*''=k-u^T\mathcal H^{-1}u\ \le\ k-\frac{V_{xG}^2}{V_{xx}}
 = k\left(1-\frac{64}{1-21V_*/C}\right)<-63k .
\end{equation}
The first inequality is the one of Cauchy and Schwarz, applied to the path~\eqref{eq:ray}. At $x=1$ stationarity gives $V_{xx}=2C-42V_*>0$ and $V_{xG}=8V_G$, and $V_G^2=2Ck$ because $C$ is a square in $G$. The number $63=8^2-1$ comes from the eighth power of $x$ with which the energy of the flux grows when the space shrinks. The relaxation of the fields thus turns a convex function of the flux into a strongly concave one. (For the six-dimensional Einstein--Maxwell landscape a related statement about the flux \emph{squared} is known~\cite{Brown:2010mf}.) At the DST vacuum $V_*''/k=-158.5$, and $99\%$ of the sum $u^T\mathcal H^{-1}u$ comes from the lightest modulus. The question is therefore whether this one field can move inside a bubble.

For a straight brane eq.~\eqref{eq:charge} gives the radius of the bubble in flat space,
\begin{equation}\label{eq:radius}
 \rho=\frac{3\sigma}{\Delta V}\simeq\frac{3M_4}{2\sqrt{\Eg^{(0)}}} ,
\end{equation}
which does not depend on the number of units that the brane removes. The second perfect square fixes $\Eg^{(0)}\simeq\Dc/3$, and with the mass of section~\ref{sec:line} the product $\rho\,m_{\min}$ is close to $1/2$. The bubble is smaller than the Compton wavelength of the lightest modulus, and this field can hardly move. For a constant source in a flat ball its mean displacement, in units of the one in the new vacuum, is
\begin{equation}\label{eq:mean}
 1-4I_2(m\rho)K_2(m\rho)\simeq\tfrac16(m\rho)^2\quad\text{for small }m\rho .
\end{equation}

We solved the radial equations with gravity and the ten metric fields for $1\le n\le24$ (appendix~\ref{app:membranes}). At the DST vacuum the lightest modulus covers, at the centre of the bubble, $3.7\%$ of the distance to its new value for eleven units and $3.6\%$ for twelve. Strongly tilted branes make larger bubbles, but even there the fraction stays below $17\%$, and eq.~\eqref{eq:B} agrees with all 24 solutions within $2\%$ (figure~\ref{fig:branes}b). At each of the 43 dS minima on the line eleven units have the lowest action and twelve the second lowest. If the difference of the two vacuum energies is used in the thin-wall formula instead, the order of the two is reversed at \emph{every} one of these points. If only the lightest modulus is held fixed while the other nine fields settle, the formula reproduces the order and even the difference of the two actions, to better than one percent of its value. The order of the channels is thus decided by the response of a single field. For walls between scale-separated AdS vacua, where the boundary conditions of a light scalar are important as well, see ref.~\cite{Menet:2026zqj}.

The two actions differ by only $0.66\%$. Most corrections cancel in the comparison, because the two branes wrap almost the same cycle in the same geometry. The order would be reversed by a correction to the brane with eleven units alone that increases its tension by $0.165\%$ or reduces the energy that it releases by $1.6$ ppm of $\Dc$.

\subsection{Other channels and other members}\label{sec:others}

Among the other channels we found none that is comparably fast, with one possible exception. For branes that also change $n_1$ or $n_2$ within the odd family we estimate exponents above $3.9\times10^{31}$, with all fields at rest. A brane that leads to the even family could discharge $n_2$ altogether and release a quarter of $\Dc$. But it has to wrap a cycle that is at least 4,500 times larger than that of a single unit of $g$, and for the step to $(l_1,l_2,G)=(0,0,79964)$ its exponent exceeds $10^{34}$ in the same approximation. Very large jumps of the flux can dominate in some landscapes~\cite{Brown:2010bc,Brown:2010mf}. Here the action first rises with the charge, and even at the last AdS minimum of the line, where the potential is extrapolated very far, it is twenty times that of eleven units. The escape over the barrier towards large volume passes a saddle at $V_s=2.02\,V_{\min}$ and $v=2.19$. The action of the Coleman--De Luccia solution~\cite{Coleman:1980aw} is almost two million times that of eleven units.

The exception would be a bubble of nothing. The shortest loop with antiperiodic fermions has the length $\lambda_0=187\,\lp$. For a circle of this length Witten's action~\cite{Witten:1981gj} is $\frac14\lambda_0^2M_4^2\simeq3.2\times10^{18}$, four times the exponent for the wall. This can be no more than an order of magnitude. The loop has no continuous translation on the quotient and crosses the $E_8$ wall, and a cap would have to accommodate the gauge data there and the fluxes~\cite{Fabinger:2000jd,Blanco-Pillado:2010xww,GarciaEtxebarria:2020xsr,Draper:2023ulp}. We have no such solution, and we cannot exclude one. Casimir vacua on tori are known to have other instabilities~\cite{Aparici:2025kjj}, among them tachyons that deform the flat metric, which DST exclude here within their assumptions.

For the other members of the family the exponents follow from the scaling law. The one for the wall falls as $|l_2|^{-10}$ and those for the branes fall as $|l_2|^{-13}$. At the 8,845 minima whose shortest loop is at least $0.9\,\lambda_0$, the exponent for the wall lies between $7\times10^{17}$ and $6\times10^{18}$, and those for the branes are larger by at least ten orders of magnitude. The ratio of the two terms in the mass~\eqref{eq:charged} falls as well, from $43$ to about $43/l_2^2$ for small $l_1$. From $|l_2|=7$ on it can be smaller than one, and at 124 minima the charged mode is a tachyon from the start. The best brane depends to leading order on $|l_1l_2|$ alone, through the ratio $R$. With the shear of each vacuum, eq.~\eqref{eq:B} selects eleven units at 11,405 minima, one unit at 6,216 and twelve at 308, so that all three charges occur.

The third answer is therefore an upper bound on the exponent. In the theory of the wall at fixed metric it is $8.14\times10^{17}$, a factor of $10^{12}$ below the exponents of the M5-branes.

\section{Is it a counterexample to the de Sitter conjecture?}\label{sec:conjecture}

The previous sections took the reference potential as given. We now discuss what a vacuum with these properties would contradict, and what has to be established before it can be regarded as a vacuum of M theory.

\subsection{What the vacuum would contradict}\label{sec:contradict}

The refined conjecture~\cite{Obied:2018sgi,Garg:2018reu,Ooguri:2018wrx} requires that wherever $V$ is positive
\begin{equation}\label{eq:refined}
\frac{M_4\,|\nabla V|}{V}\ge c\qquad\text{or}\qquad-\frac{M_4^2\,\lambda_{\min}(\nabla\nabla V)}{V}\ge c'
\end{equation}
for $c,c'>0$ of order one. A positive minimum violates both conditions, whatever its lifetime, and even in the presence of flat directions. One example is enough to refute the conjecture as a statement about the interior of field space. The violation is not confined to the minimum. For $c=c'=\sqrt{2/3}$ and the ten metric directions it extends from $-0.024$ to $0.030\,M_4$ in signed distance along the valley of figure~\ref{fig:potentials}a. Beyond the barrier there is another region, slightly off the valley, where both ratios fall to $0.81$~\cite{Guleryuz:2026codeB}. The asymptotic conjectures, which concern infinite distance, remain open~\cite{Bedroya:2019snp,Rudelius:2021azq}.

Two ingredients make the vacuum possible, and neither can be omitted. The first is the negative tension of the planes. Without it every stationary point with $V>0$ would be unstable under a common rescaling of all lengths. This source also separates the model from known obstructions. The twisted geometry with its planes lies outside the hypotheses of the classical no-go theorem~\cite{Maldacena:2000mw}. On Riemann-flat manifolds, where the Casimir energy acts without such sources and without curvature, there are no dS minima above three dimensions~\cite{ValeixoBento:2025qih}, and the known solutions are maxima~\cite{Bento:2025wuu,Aparici:2026wdm}. On hyperbolic manifolds the curvature has to be reduced in another way before the Casimir energy can compete with it, for example by strong gradients of the warp factor~\cite{DeLuca:2021pej}. Without them the examples studied in ref.~\cite{Alvarez-Garcia:2026swr} have no dS critical points under control.

The second ingredient is the Casimir energy. In section~\ref{sec:shares} we found a direction in field space along which all classical energies change by the same factor. In the metric~\eqref{eq:kin} this direction gives
\begin{equation}\label{eq:slope}
 \frac{M_4|\nabla V|}V\ \ge\ \sqrt6\,\Big|1-\frac{(4-m_f-m_w)\,\Dc}{6V}\Big|
\end{equation}
wherever $V>0$. Without the Casimir energy the second term is absent. The classical potential, with the planes included, thus obeys the first condition in eq.~\eqref{eq:refined} everywhere, with $c=\sqrt6$. Only a quantum effect makes a stationary point possible.

Trans-Planckian censorship~\cite{Bedroya:2019snp} is a weaker demand. It allows a metastable vacuum but limits its total lifetime, here to $H^{-1}\ln(M_4/H)\simeq40\,H^{-1}$. For a prefactor of order $M_4^4$ the exponent would have to be at most about $4\ln(M_4/H)\simeq160$. All the channels that we computed are much slower. Even the field on the wall has an exponent near $10^{18}$, because the gauge coupling on such a large wall is tiny. A faster channel would resolve the tension, and we have not excluded one.

\subsection{What remains open}\label{sec:requirements}

The conflict with the conjecture is conditional on the existence of the vacuum. DST state explicitly what this requires, and the reference potential cannot test four of their inputs.

The first is the background. We use the charge and anomaly rules of DST for the quotient, for the links of the planes and for the wall bundle. A numerical minimum does not test them.

The second is the physics in the cores of the planes. DST assume that no light modes are bound there, and their brane probes give evidence for this. A tachyon there could remove the candidate. In the supersymmetric limit a bare OM5$^-$ plane has neither a position modulus nor a massless tensor multiplet~\cite[section~5.5]{DeLuca:2026kvb}, and the fields to which it is exposed here are weak. With $a\simeq\ell_B\simeq3.6\times10^{-7}\lp^{-1}$ they can shift the squared mass of a bound mode by about $10^{-7}$--$10^{-6}\,\lp^{-2}$, if the couplings have their natural size. A gap of a few times $10^{-3}\lp^{-1}$ for all modes that are bound to a single plane in flat space would be enough. Even a stable core can shift the tension, which is the most sensitive quantity of section~\ref{sec:knownform}.

The third is the behaviour of short internal waves. In the band $0.12<|k|\lp\le0.36$ DST estimate that a fraction $0.487$ of the leading stiffness remains, and they assume at least $0.28$. Even if all waves are stable, their displacement lowers the energy, and this is part of their estimate~\cite[eqs.~(C.27), (C.32)]{DeLuca:2026kvb}.

The fourth is the size of the quantum corrections beyond the leading Casimir energy. Of the 279 ppm, 194 are estimates of the remaining one-loop terms, of higher loops and of local operators. They rest on power counting with coefficients of order one and are not bounds, as DST emphasise~\cite[sections~1.2 and~5.5]{DeLuca:2026kvb}. If their complete estimate can be carried over to the larger region of section~\ref{sec:anyform}, by the rule of section~\ref{sec:familytolerance}, the tolerance of 900 ppm leaves room for an error by a factor of two.

If all four are settled in favour of the vacuum, it refutes the refined conjecture in the interior of field space, and so do many other members of the family. If the conjecture is true, at least one of them must fail. The fourth answer is therefore that the vacuum is at present a candidate for a counterexample.

\section{Discussion}\label{sec:discussion}

The four answers can be traced back to two facts. The first is that the vacuum lies next to the double zero of a perfect square. This keeps the barrier low, so that corrections of unknown form have to stay below about one part in a thousand of the Casimir energy. It also makes the energies of neighbouring fluxes nearly equal. For this reason the flux can absorb many corrections of known form, and the transitions by branes are very slow. The field on the wall is the exception. The flux $G$ consists of ten thousand small units, but the field balances a third of the Casimir energy as a whole, and to leading order no dS vacuum survives its loss.

The second fact is that these vacua are supported by a quantum effect. Without it the potential would have a slope of at least $\sqrt6$ everywhere. The effect decreases with a definite power of the size, and this gives the family its structure. The scaling law follows from it, and so do the finite number of admissible fluxes and the density of the vacuum energies near zero. To leading order the complete landscape is encoded in one function, the Casimir energy of a tilted five-torus.

Three results do not depend on whether the DST vacuum exists. The first is that a list of vacua does not determine how they decay. If the tension of a brane is tied to its charge as in eq.~\eqref{eq:charge}, the radius of the bubble follows from the energy $\mathcal E$ of the flux alone, and every modulus with a mass well below $2\sqrt{\mathcal E}/(3M_4)$ hardly responds. The energy that is released is then closer to the one at fixed fields than to the difference of the vacuum energies, and the order of the channels can change. The second result is that a freely acting quotient may protect a magnetic field against small fluctuations only. A mode that it projects out can return with momentum~\cite{Sen:1998ex}, and if the circle is long, a Wilson line can compensate this momentum at a small cost. The third result is that a quantum effect can limit the vacua to finitely many fluxes, and the scaling law shows why.

For the lifetime the open question is whether a bubble of nothing can carry the fluxes and the gauge data of the wall. One could also try to raise the barrier for the field on the wall, which is low because the glide shifts the long circle $y$. If it shifted the short circle $v$ instead, the quotient would have further fixed points and thus further planes~\cite{Guleryuz:2026codeB}.

The next steps, however, should address the existence of the vacuum. The most useful ones are a computation of the modes bound to a bare OM5$^-$ plane, for which a small mass gap would already exclude a tachyon, a bound on the short waves, and a calculation of the loop corrections that are so far estimated. Each of them could remove the candidate, and together with a check of the background they would go far towards establishing it. Whether string theory has dS vacua remains an open question. In this model it has become four smaller ones, and each of them can be addressed by a calculation.

\section*{Acknowledgments}
The author is grateful to De Luca, Silverstein and Torroba for making their code available, and acknowledges the extensive use of AI tools (OpenAI Codex, Anthropic Claude, and Google Gemini) at various stages of this work. The author is responsible for the scientific content. 

\paragraph{Data and code availability.}
{\emergencystretch=5em The numerical code, the tables, the scripts for the figures, the computer-assisted proofs and the Lean~4 proofs are available at \repo~\cite{Guleryuz:2026codeB}. \par}

\appendix
\addtocontents{toc}{\protect\setcounter{tocdepth}{1}}
\section{The reference potential}\label{app:numerics}

\subsection{The metric on the space of fields}

Let $L_{i,0}$ be the lengths of the DST minimum and set $y_i=\ln(L_i/L_{i,0})$. The reduced metric on the ten fields $y^a$, which also defines their masses, is in units of $M_4^2$
\begin{equation}\label{eq:kin}
 \gamma_{ab}\,\mathrm dy^a\mathrm dy^b=\sum_i\mathrm dy_i^2+\tfrac12\Big(\sum_i\mathrm dy_i\Big)^2+
 \tfrac12\big(\omega_x^2+\omega_y^2+\omega_w^2\big) ,
\end{equation}
with $\omega_x=\mathrm dd_x+d_x\,\mathrm d\ln(L_x/L_u)$, $\omega_y=\mathrm dd_y+d_y\,\mathrm d\ln(L_y/L_v)$ and $\omega_w=\mathrm dd_w+d_w\,\mathrm d\ln(L_w/L_f)$.

\subsection{Relations at a stationary point}\label{app:relations}

Two rescalings at fixed shears change all classical energies in eq.~\eqref{eq:V} by a common factor. Under the first one $L_f$ and $L_w$ grow as $\mu^{-1}$ and the other lengths as $\mu^2$, so that these energies are multiplied by $\mu^{-10}$ and $v$ by $\mu^8$. Under the second one $L_x$, $L_y$, $L_u$ and $L_v$ grow as $\mu$, $L_f$ and $L_w$ as $\mu^2$ and $L_z$ as $\mu^{-4}$. The classical energies then stay the same, and $v$ is multiplied by $\mu^4$. The potential is stationary under both if
\begin{equation}
 m_f+m_w=4-\frac{6V}{\Dc} ,\qquad 4m_z-(m_u+m_v)-2(m_f+m_w)=-\frac{4V}{\Dc} .
\end{equation}
Together with $\sum_im_i=11$ this is eq.~\eqref{eq:pressures}. At leading order and $V=0$, the variation of $L_u/L_v$ at fixed product gives $(m_u-m_v)D=2(E_2+E_{\rm wall}-E_1)$, and the variation of $L_w$ gives $m_wD=2(E_1+E_2)$. With the shares~\eqref{eq:shares} these are the powers~\eqref{eq:powers}. For eq.~\eqref{eq:curve} one uses $a=\ell_B$ in the form $L_xL_y=L_f^2L_uL_vL_z/(2q)$. The ratios $E_1E_2/D^2$ and $E_2E_gE_{\rm wall}/D^3$ then depend on the lengths only through $\Phi_{1/2}$ and $\Phi_0$.

\subsection{The Casimir sum and the census}\label{app:casimir}\label{app:scan}

In $\Gamma(11/2)|\lambda|^{-11}=\int_0^\infty\mathrm dt\,t^{9/2}e^{-t|\lambda|^2}$ we resum the part with small $t$ by Poisson's formula, where the half shifts become alternating signs. Both sums then converge exponentially. A second program, which shares no code with the first, evaluates the integral directly, with its own derivatives and its own solver. It reproduces all minima of the census with their energies and the signs of their Hessians.

On the branch of the DST vacuum we first continue, for each $l_2$, the solution with $V=0$ in $l_1$. From there we use $V/\Dc$ as the parameter and solve for $G$ and the ten fields until the least eigenvalue of the Hessian vanishes. We then solve again at each allowed flux between the two ends. In the search for further branches we solved the leading-order equations~\eqref{eq:powers} for both tilts, starting from more than a million random shapes, in which each ratio of two lengths varies over eight orders of magnitude. Away from this limit we solved the full equations for the ten fields and $G$ at 1,000 random real values of $l_1$, $l_2$ and $V/\Dc$, from 60 starting points each. The 221 minima that we found lie on the same four branches.

For the certificates let $f$ be the bracket of eq.~\eqref{eq:V} divided by the volume, $y_0$ the numerical solution, and $T$ a matrix with $T^T(\partial^2f)\,T\simeq1$. On a box of half-width $10^{-9}$ or less around $y_0$ we enclose $T^T(\partial^2f)\,T-1$ and $T^T\partial f(y_0)$ in ball arithmetic~\cite{Johansson:2017arb}, including all windings that are left out. If their norms are small enough, the map $z\mapsto z-T^T\partial f(y_0+Tz)$ is a contraction. The box then contains exactly one stationary point, $f$ is convex there, and the value and the gradient at $y_0$ bound the energy from below. The test succeeds for all 18,379 minima. For the smallest energy~\eqref{eq:small} it gives $V\ge6.9\times10^{-8}\Dc$.

\subsection{Finitely many vacua}\label{app:finite}

We outline the proof of section~\ref{sec:finite}. The complete one is contained in the repository~\cite{Guleryuz:2026codeB}. We measure all terms in the bracket of eq.~\eqref{eq:V} in units of $\ell_B^2/4$ and write $\alpha=a/\ell_B$, $h$ for the sum, $d$ for the Casimir energy, $p$ for the wall and $u_1^2$, $u_2^2$, $c^2$ for $E_1$, $E_2$, $E_g$, with $S_1=d_x^2+u_1^2$ and $S_2=d_y^2+u_2^2$. On the path of eq.~\eqref{eq:ray} the first derivative of $V$ vanishes and the second one is not negative. Together with the equations for $L_x$, $L_y$, $d_x$ and $d_y$ this gives
\begin{gather}
 (1-\alpha)^2+d_w^2+p=c^2+7h,\qquad d=S_1+S_2+2c^2+6h,\qquad c^2\ge21h>0,\nonumber\\
 p=S_2-S_1>0,\qquad \alpha(1-\alpha)=S_2+c^2+\tfrac12h .\label{eq:step1}
\end{gather}
The second and the third relation imply $d\ge48h$, which is the bound~\eqref{eq:share}. For $n_2=0$ the equation for $d_y$ would imply $S_2\le\frac14S_1$, in contradiction to $p>0$, and similarly $G=0$ is excluded.

The amplitude $b$ enters through $G\to G+16b^2$ and through a term $32qb^2/(L_zL_x^2L_y^2)$ in $E_{\rm wall}$~\cite[eq.~(4.15)]{DeLuca:2026kvb}. On the path of eq.~\eqref{eq:ray} this gives $V=x^6[A+x(Pb^2-B)+x^2(c_0+Kb^2)^2]$. For $b\ne0$ one can vary $b$ such that $x(c_0+Kb^2)$ stays fixed. Then only the powers $x^6$ and $x^7$ remain, and $V''=-42V$ at a stationary point. Every minimum with $V>0$ therefore has $b=0$.

The sum over the windings decreases so quickly that $L_uL_vL_fL_wL_z\,D\le\mathrm{const}\cdot\varrho_s^{-6}$ for every shape, where $\varrho_s^2=L_u^2+L_v^2+L_z^2+\frac1{72}L_f^2+\frac12L_w^2$. If $L_x$ and $L_y$ are eliminated in favour of $p$ and $\alpha$, the relations~\eqref{eq:step1} turn this into $|n_2|\le\mathrm{const}\cdot\varrho_s^{-3/2}$, which is eq.~\eqref{eq:holds}. In the same way $|n_1n_2|$ is bounded by a constant and $|G|\le7L_f^2L_z/q$. Since $|n_2|\ge\frac23$ and $|G|\ge2$, the size $\varrho_s$ is bounded from both sides, and with it all three fluxes. Similar estimates bound each length from below, so that all minima lie in a compact region. For the last statement one uses that $V$ is real analytic. By the inequality of \L{}ojasiewicz~\cite{Feehan:2019loj} all critical points near a given one have the same energy, and finitely many of these neighbourhoods cover the critical points in the compact region.

The proof in Lean~4 treats all local minima of the ten-field potential with $V>0$, for all integers $l_1$, $l_2$, $G$ and both tilts. It includes the convergence, the derivatives and the analyticity of the winding sum, and it assumes the inequality of \L{}ojasiewicz in the last step. The scaling law has been verified for the potential without shears.

\section{Closed regions for corrections of any form}\label{app:tolerance}

The proof of section~\ref{sec:anyform} works on finite regions in the space of fields. Let $s_-$ be the volume saddle of $W_-$ and $L=\sum_{i=1}^7(s_--m_-)_i$. In the ten log-length and shear coordinates we use the last nine columns $A_\perp$ of the chart of ref.~\cite{DSTcode} and take the cylinder
\begin{equation}
 y=m_-+t(s_--m_-)/L+A_\perp z,\qquad
 -0.35\le t\le L,\quad \|z\|_2\le r_\perp ,
\end{equation}
with $L\simeq0.947$ and $r_\perp=0.076$ for the DST vacuum, and $L\simeq0.934$ and $r_\perp=0.077$ for the second one in eq.~\eqref{eq:ppm}. Its axis passes through the minimum $m_-$ at $t=0$ and ends at the saddle $s_-$, and both $m_0$ and $m_+$ lie inside. All periodic angles are included, and the wall amplitude covers $|b|\le2$ in DST units. The flux and the wall terms increase with $b^2$ on both cylinders, so that it suffices to take $b=0$ inside.

We cut the cylinders into 130 and 129 slabs and expand the potential about the centre of each slab to fourth order in the ten coordinates. The higher orders and the windings outside a large ball are bounded analytically, and the pivots of the quadratic form that remains bound its least eigenvalue. All operations are carried out in ball arithmetic. As a check we minimised $W_--W_+(m_+)$ over the boundary with the second program, from 460 starting points. The smallest values are $43$ and $17$ ppm of $\Dc(m_-)$. The regions of the two samples in section~\ref{sec:familytolerance} are built in the same way, with columns $A_\perp$ that are orthonormal with respect to the second derivatives of $W_-$ at the respective $m_-$, divided by $\Dc(m_-)$. For the second sample we also bound the shortest loop from below on every slab. The rescaled estimate lies between $279$ and $486$ ppm at these vacua and reaches $718$ ppm at the edge of the regions.

\section{Bubbles}\label{app:bubbles}

\subsection{The field on the \texorpdfstring{$E_8$}{E8} wall}\label{app:wall}

\emph{The two angles.} In the bundle of DST three charged roots of $E_8$ are periodic along $v$, $t$ and $s$~\cite[appendix~A.1]{DeLuca:2026kvb}. They are mutually orthogonal, the holonomy around $u$ permutes them, and the glides preserve their sum~\cite{Guleryuz:2026codeB}. We work in the diagonal $SU(2)$ of the three, with generators $T_a$ and $T_3=3V_m$. It lives on a circle of length $3L_u$, because the holonomy permutes the three roots. The two angles are the holonomies $Y=e^{i\chi T_3}$ along $y$ and $U=e^{i\theta T_3}$ along the long circle. At $x=0$ the first glide, which maps $(x,y,u)$ to $(-x,y+\frac12,-u)$, requires a transport $\mathcal A$ along half a period of $y$ with $\mathcal A^2=Y$ and $\mathcal A U\mathcal A^{-1}=U^{-1}$. The solutions are $\theta=0$ with $\chi$ free and $\chi=\pi$ with $\theta$ free. They are the two parts of the green line in figure~\ref{fig:wall}a, and at the corner one passes into the other without a cost. At $x=L_x/4$ we keep the values $\theta=\pi/2$ and $\chi=0$ of the vacuum.

\emph{The sharp edge.} A bubble that is larger than $L_y$ and than the width of the charged mode is described by the action
\begin{equation}\label{eq:slab}
 S=\frac{S_0}2\int\mathrm d^4r\int_0^{L_x/4}\!\mathrm dx\,\big[(\partial\theta)^2+\tau^2(\partial\chi)^2\big],\qquad
 S_0=\frac{2\mathcal WL_x}{\pi^2},\quad \tau=\frac{3L_u}{L_y} ,
\end{equation}
with derivatives in all five directions, with $\chi=\pi$ at $x=0$ inside the radius $\rho$ and $\theta=0$ outside. These are two problems of electrostatics. If $\rho$ is small against $L_x/4$, $\chi$ is the potential of a charged four-dimensional ball and $\theta$ the potential in front of a conducting plane with a hole. Relative to the vacuum the action is
\begin{equation}\label{eq:sharp}
 S(\rho)=S_0\Big(\frac{8\pi^3}3\,\tau^2\rho^3-\frac{32\pi^3}{45}\,\frac{\rho^5}{L_x^2}\Big) ,
\end{equation}
and its maximum at $\rho=\frac32\tau L_x$ is eq.~\eqref{eq:Bwall}. The other end of the interval raises the action by $1.480\%$. Gravity and the moduli can be ignored, since $\rho H=1.6\times10^{-5}$ and $\rho\,m_{\min}=1.5\times10^{-4}$.

\emph{The core.} At the edge the charged field has to be included. The fields are two vectors $\Phi$ and $\Psi$ in the plane of $T_3$ and $T_2$, which point along $T_3$ away from the edge with the lengths $\theta$ and $\tau(\chi-\pi)$, and a gauge field in the $(r,x)$ plane along $T_1$, with the field strength $f$, which rotates them. In units $L_x=1$ the action is
\begin{equation}\label{eq:hitchin}
 S=\frac{S_0}2\int\mathrm d^4r\,\mathrm dx\,\Big[|D\Phi|^2+|D\Psi|^2+\beta^2f^2+\frac{(\Phi\times\Psi)^2}{\beta^2}\Big],\qquad
 \beta=\frac{3L_u}{2L_x}=1.65\times10^{-4} .
\end{equation}
Close to the edge, where the curvature of the bubble can be neglected, the bracket is the energy of Hitchin's self-duality equations~\cite{Hitchin:1986vp}. We put the gauge field on the links of graded meshes with up to $114{,}000$ unknowns and find the saddle by Newton's method. The action converges to $1.0144\,B_0$, and on the finest mesh the virial theorem holds to $2\times10^{-4}$. The second variation has one negative eigenvalue, close to the value $-3/\rho^2$ of a thin wall.

\emph{The field along the fibre.} The one-form $\omega=f_4+(d_wL_w/L_f-\frac18p_3')\,\mathrm ds$ of the fibre obeys $\mathrm d\omega=4\,\mathrm dx\wedge\mathrm dy$. A gauge field $c\,\omega$ adds $4c$ to the field strength $F_{xy}=\partial_x\chi$. This is the only component outside eq.~\eqref{eq:hitchin} that the bubble sources. Its mass $a=4L_f/(L_xL_y)$ is small compared with $1/\rho$, so that it responds weakly. To second order in $c$ it lowers the action by $0.06\%$.

\emph{The upper bound.} We take a single configuration with the boundary values of a bubble and dilate it by a factor $\lambda$ in the four external dimensions. The action relative to the vacuum is then exactly
\begin{equation}\label{eq:dilation}
 S(\lambda)=\lambda^2\,\mathcal T+\lambda^4\,\mathcal U,\qquad \max_\lambda S=-\frac{\mathcal T^2}{4\,\mathcal U}\quad(\mathcal T>0>\mathcal U),
\end{equation}
and it vanishes for $\lambda\to0$, so that the path can begin at the vacuum. The fields are bilinear functions on a grid with rational values at the nodes, so that $\mathcal T$ and $\mathcal U$ are known exactly up to the prefactors. The result is $1.0226\,B_0<8.14\times10^{17}$. The four-form that the Chern--Simons form of the wall induces in the bulk raises this number by less than one part in $10^4$~\cite{Guleryuz:2026codeB}.

\emph{After the decay.} At the end of the unwinding $F_{xy}$ is constant, and a constant field along the fibre can cancel it. If $t$ denotes the part that is cancelled, the terms of the potential that change are
\begin{equation}\label{eq:flat}
 \frac{24q}{L_zL_x^2L_y^2}\,(1-t)^2+E_g\big(G-12\,t(2-t)\big) ,
\end{equation}
where the shift of $G$ comes from the relative Chern--Simons form. Both terms decrease with $t$ at all minima of the census, and at $t=1$ the connection is flat. Without the energy of the wall the stationary equations give to leading order, with $h=V/\Dc$,
\begin{equation}\label{eq:after}
 E_1=E_2=(\tfrac12+4h)\,D,\qquad E_g=-7h\,D ,
\end{equation}
so that $V$ is negative. The rescaling $L_x\to cL_x$, $L_y\to L_y/c$, $n_1\to cn_1$, $n_2\to n_2/c$ is now a symmetry, and $h$ depends on $|l_1l_2|$ alone. It falls from zero at $|l_1l_2|=414$, where the curve of dS vacua ends, to $-0.106$ near $|l_1l_2|=7.4$, and at $|l_1l_2|=5.9$ the minimum meets a saddle and disappears. We have also solved the complete equations, with $G-12$ in place of $G$, for the fluxes of all 17,929 members. The minimum exists in $17{,}287$ cases, among them all members with $|l_2|=1$ and $7\le|l_1|\le399$. For $|l_1l_2|<7.6$ there can be a second minimum. At $218$ further members it is the only one, but there $L_w<6\,\lp$, and the potential is not reliable. For the fluxes of the DST vacuum we find neither of the two.

\subsection{Membranes and the barrier}\label{app:membranes}

In the radial problems we hold the metric~\eqref{eq:kin} at its value in the parent vacuum. For small bubbles we eliminate the lapse and use the radius of the three-sphere as the coordinate. The flux is $G-8n$ inside the wall and $G$ outside, the tension~\eqref{eq:sigma} is evaluated at the fields on the wall, and the action of the false vacuum is subtracted. We require regular fields at the centre and the parent values at the radius $\rho+12/m_{\min}$, or at $0.97/H$ if this is smaller, vary the fields and $\ln\rho$ together, and extrapolate the competing pairs quadratically in the mesh spacing. A linear calculation, in which the fields respond as in eq.~\eqref{eq:mean} and the gradient of the tension is included, reproduces the 86 competing actions on the DST line within $0.006\%$.

The order of eleven and twelve units is stable against the corrections that we have studied. Each correction of section~\ref{sec:knownform}, normalised to $\pm279$ ppm at the DST vacuum, acts on both walls and leaves a gap of $0.59$--$0.72\%$. Near $R_-$, where the best charge changes from eleven units to one, gravity favours the larger bubble with one unit and the motion of the fields favours eleven, and the radial solutions have to decide. On the line $(l_1,l_2)=(173,1)$ they prefer one unit at the last seven of 37 minima, where eq.~\eqref{eq:B} still selects eleven.

For the bounce to large volume this radius turns around, and we use the proper distance as the coordinate, with regular fields at both poles. From meshes with up to 1200 cells we extrapolate to $1.5676\times10^{36}$, which lies below the action $1.70\times10^{36}$ of the homogeneous solution on top of the barrier~\cite{Hawking:1981fz}, as it must. A single field along the valley gives $1.5679\times10^{36}$ and one negative homogeneous mode in the gauge-invariant reduction~\cite{Khvedelidze:2000cp,Gratton:2000fj,Lee:2014uza}.

\bibliography{refs}

@article{DeLuca:2026kvb,
    author = "De Luca, G. Bruno and Silverstein, Eva and Torroba, Gonzalo",
    title = "{A Frontier de Sitter model in M theory}",
    eprint = "2612.30255",
    archivePrefix = "arXiv",
    primaryClass = "hep-th",
    month = "12",
    year = "2026"
}

@article{Bedroya:2019snp,
    author = "Bedroya, Alek and Vafa, Cumrun",
    title = "{Trans-Planckian Censorship and the Swampland}",
    eprint = "1909.11063",
    archivePrefix = "arXiv",
    primaryClass = "hep-th",
    doi = "10.1007/JHEP09(2020)123",
    journal = "JHEP",
    volume = "09",
    pages = "123",
    year = "2020"
}

@article{Obied:2018sgi,
    author = "Obied, Georges and Ooguri, Hirosi and Spodyneiko, Lev and Vafa, Cumrun",
    title = "{De Sitter Space and the Swampland}",
    eprint = "1806.08362",
    archivePrefix = "arXiv",
    primaryClass = "hep-th",
    reportNumber = "CALT-TH-2018-020, IPMU18-0100",
    month = "6",
    year = "2018"
}

@article{Garg:2018reu,
    author = "Garg, Sumit K. and Krishnan, Chethan",
    title = "{Bounds on Slow Roll and the de Sitter Swampland}",
    eprint = "1807.05193",
    archivePrefix = "arXiv",
    primaryClass = "hep-th",
    doi = "10.1007/JHEP11(2019)075",
    journal = "JHEP",
    volume = "11",
    pages = "075",
    year = "2019"
}

@article{Ooguri:2018wrx,
    author = "Ooguri, Hirosi and Palti, Eran and Shiu, Gary and Vafa, Cumrun",
    title = "{Distance and de Sitter Conjectures on the Swampland}",
    eprint = "1810.05506",
    archivePrefix = "arXiv",
    primaryClass = "hep-th",
    doi = "10.1016/j.physletb.2018.11.018",
    journal = "Phys. Lett. B",
    volume = "788",
    pages = "180--184",
    year = "2019"
}

@article{Witten:1981gj,
    author = "Witten, Edward",
    title = "{Instability of the Kaluza-Klein Vacuum}",
    reportNumber = "PRINT-81-0441 (PRINCETON)",
    doi = "10.1016/0550-3213(82)90007-4",
    journal = "Nucl. Phys. B",
    volume = "195",
    pages = "481--492",
    year = "1982"
}

@article{GarciaEtxebarria:2020xsr,
    author = "Garc{\'\i}a Etxebarria, I{\~n}aki and Montero, Miguel and Sousa, Kepa and Valenzuela, Irene",
    title = "{Nothing is certain in string compactifications}",
    eprint = "2005.06494",
    archivePrefix = "arXiv",
    primaryClass = "hep-th",
    doi = "10.1007/JHEP12(2020)032",
    journal = "JHEP",
    volume = "12",
    pages = "032",
    year = "2020"
}

@article{Fabinger:2000jd,
    author = "Fabinger, Michal and Horava, Petr",
    title = "{Casimir effect between world branes in heterotic M theory}",
    eprint = "hep-th/0002073",
    archivePrefix = "arXiv",
    reportNumber = "CALT-68-2255, CITUSC-00-004, PRA-HEP-00-02",
    doi = "10.1016/S0550-3213(00)00255-8",
    journal = "Nucl. Phys. B",
    volume = "580",
    pages = "243--263",
    year = "2000"
}

@article{Coleman:1980aw,
    author = "Coleman, Sidney R. and De Luccia, Frank",
    title = "{Gravitational Effects on and of Vacuum Decay}",
    reportNumber = "SLAC-PUB-2463",
    doi = "10.1103/PhysRevD.21.3305",
    journal = "Phys. Rev. D",
    volume = "21",
    pages = "3305",
    year = "1980"
}

@article{Nielsen:1978rm,
    author = "Nielsen, N. K. and Olesen, P.",
    title = "{An Unstable Yang-Mills Field Mode}",
    reportNumber = "NBI-HE-78-17",
    doi = "10.1016/0550-3213(78)90377-2",
    journal = "Nucl. Phys. B",
    volume = "144",
    pages = "376--396",
    year = "1978"
}

@article{Brown:1988kg,
    author = "Brown, J. David and Teitelboim, C.",
    title = "{Neutralization of the Cosmological Constant by Membrane Creation}",
    doi = "10.1016/0550-3213(88)90559-7",
    journal = "Nucl. Phys. B",
    volume = "297",
    pages = "787--836",
    year = "1988"
}

@article{Parke:1982pm,
    author = "Parke, Stephen J.",
    title = "{Gravity, the Decay of the False Vacuum and the New Inflationary Universe Scenario}",
    reportNumber = "SLAC-PUB-2908",
    doi = "10.1016/0370-2693(83)91376-X",
    journal = "Phys. Lett. B",
    volume = "121",
    pages = "313--315",
    year = "1983"
}

@article{Khvedelidze:2000cp,
    author = "Khvedelidze, Arsen and Lavrelashvili, George V. and Tanaka, Takahiro",
    title = "{On cosmological perturbations in closed FRW model with scalar field and false vacuum decay}",
    eprint = "gr-qc/0001041",
    archivePrefix = "arXiv",
    doi = "10.1103/PhysRevD.62.083501",
    journal = "Phys. Rev. D",
    volume = "62",
    pages = "083501",
    year = "2000"
}

@article{Gratton:2000fj,
    author = "Gratton, Steven and Turok, Neil",
    title = "{Homogeneous modes of cosmological instantons}",
    eprint = "hep-th/0008235",
    archivePrefix = "arXiv",
    doi = "10.1103/PhysRevD.63.123514",
    journal = "Phys. Rev. D",
    volume = "63",
    pages = "123514",
    year = "2001"
}

@article{Lee:2014uza,
    author = "Lee, Hakjoon and Weinberg, Erick J.",
    title = "{Negative modes of Coleman-De Luccia bounces}",
    eprint = "1408.6547",
    archivePrefix = "arXiv",
    primaryClass = "hep-th",
    doi = "10.1103/PhysRevD.90.124002",
    journal = "Phys. Rev. D",
    volume = "90",
    number = "12",
    pages = "124002",
    year = "2014"
}

@article{Bousso:2000xa,
    author = "Bousso, Raphael and Polchinski, Joseph",
    title = "{Quantization of four form fluxes and dynamical neutralization of the cosmological constant}",
    eprint = "hep-th/0004134",
    archivePrefix = "arXiv",
    reportNumber = "SU-ITP-00-12, NSF-ITP-00-40",
    doi = "10.1088/1126-6708/2000/06/006",
    journal = "JHEP",
    volume = "06",
    pages = "006",
    year = "2000"
}

@misc{Guleryuz:2026codeB,
  author        = "Guleryuz, Omer",
  title         = "{Numerical code and Lean 4 proofs for `Four questions for a frontier de Sitter vacuum'}",
  howpublished  = "\href{https://github.com/GuleryuzOmer/frontier-ds-four-questions}{\texttt{GuleryuzOmer/frontier-ds-four-questions}}, version 1.0.0, Zenodo, \href{https://doi.org/10.5281/zenodo.25684255}{\texttt{doi:10.5281/zenodo.25684255}}",
  year          = "2026"
}

@article{Horava:1996ma,
    author = "Horava, Petr and Witten, Edward",
    title = "{Eleven-dimensional supergravity on a manifold with boundary}",
    eprint = "hep-th/9603142",
    archivePrefix = "arXiv",
    reportNumber = "IASSNS-HEP-96-17, PUPT-1597",
    doi = "10.1016/0550-3213(96)00308-2",
    journal = "Nucl. Phys. B",
    volume = "475",
    pages = "94--114",
    year = "1996"
}

@article{Danielsson:2018ztv,
    author = "Danielsson, Ulf H. and Van Riet, Thomas",
    title = "{What if string theory has no de Sitter vacua?}",
    eprint = "1804.01120",
    archivePrefix = "arXiv",
    primaryClass = "hep-th",
    reportNumber = "UUITP-09/18, UUITP-09-18",
    doi = "10.1142/S0218271818300070",
    journal = "Int. J. Mod. Phys. D",
    volume = "27",
    number = "12",
    pages = "1830007",
    year = "2018"
}

@article{Dine:2020vmr,
    author = "Dine, Michael and Law-Smith, Jamie A. P. and Sun, Shijun and Wood, Duncan and Yu, Yan",
    title = "{Obstacles to Constructing de Sitter Space in String Theory}",
    eprint = "2008.12399",
    archivePrefix = "arXiv",
    primaryClass = "hep-th",
    reportNumber = "SCIPP 20/08",
    doi = "10.1007/JHEP02(2021)050",
    journal = "JHEP",
    volume = "02",
    pages = "050",
    year = "2021"
}

@article{Rudelius:2021azq,
    author = "Rudelius, Tom",
    title = "{Asymptotic observables and the swampland}",
    eprint = "2106.09026",
    archivePrefix = "arXiv",
    primaryClass = "hep-th",
    doi = "10.1103/PhysRevD.104.126023",
    journal = "Phys. Rev. D",
    volume = "104",
    number = "12",
    pages = "126023",
    year = "2021"
}

@article{Maldacena:2000mw,
    author = "Maldacena, Juan Martin and Nunez, Carlos",
    editor = "Duff, Michael J. and Liu, J. T. and Lu, J.",
    title = "{Supergravity description of field theories on curved manifolds and a no go theorem}",
    eprint = "hep-th/0007018",
    archivePrefix = "arXiv",
    doi = "10.1142/S0217751X01003937",
    journal = "Int. J. Mod. Phys. A",
    volume = "16",
    pages = "822--855",
    year = "2001"
}

@article{Brown:2010bc,
    author = "Brown, Adam R. and Dahlen, Alex",
    title = "{Small Steps and Giant Leaps in the Landscape}",
    eprint = "1004.3994",
    archivePrefix = "arXiv",
    primaryClass = "hep-th",
    doi = "10.1103/PhysRevD.82.083519",
    journal = "Phys. Rev. D",
    volume = "82",
    pages = "083519",
    year = "2010"
}

@article{Brown:2010mg,
    author = "Brown, Adam R. and Dahlen, Alex",
    title = "{Giant Leaps and Minimal Branes in Multi-Dimensional Flux Landscapes}",
    eprint = "1010.5241",
    archivePrefix = "arXiv",
    primaryClass = "hep-th",
    reportNumber = "PUPT-2356",
    doi = "10.1103/PhysRevD.84.023513",
    journal = "Phys. Rev. D",
    volume = "84",
    pages = "023513",
    year = "2011"
}

@article{Brown:2010mf,
    author = "Brown, Adam R. and Dahlen, Alex",
    title = "{Bubbles of Nothing and the Fastest Decay in the Landscape}",
    eprint = "1010.5240",
    archivePrefix = "arXiv",
    primaryClass = "hep-th",
    reportNumber = "PUPT-2357",
    doi = "10.1103/PhysRevD.84.043518",
    journal = "Phys. Rev. D",
    volume = "84",
    pages = "043518",
    year = "2011"
}

@article{Lanza:2020qmt,
    author = "Lanza, Stefano and Marchesano, Fernando and Martucci, Luca and Valenzuela, Irene",
    title = "{Swampland Conjectures for Strings and Membranes}",
    eprint = "2006.15154",
    archivePrefix = "arXiv",
    primaryClass = "hep-th",
    doi = "10.1007/JHEP02(2021)006",
    journal = "JHEP",
    volume = "02",
    pages = "006",
    year = "2021"
}

@misc{DSTcode,
 author="De Luca, G. Bruno and Silverstein, Eva and Torroba, Gonzalo",
 title="{A Frontier de Sitter model in M theory. Numerical calculations, reference data and Lean proofs}",
 howpublished="\href{https://github.com/gbdl/ds-frontier/tree/17e778f1a80e3e3f0ec495c77283360f00e2feb4}{\texttt{gbdl/ds-frontier}}, commit \texttt{17e778f}",
 year="2026"
}

@article{Etheredge:2025rkn,
    author = "Etheredge, Muldrow and Heidenreich, Ben and Pittman, Nicholas and Rauch, Sebastian and Reece, Matthew and Rudelius, Tom",
    title = "{Confined monopoles and failure of the Lattice Weak Gravity Conjecture}",
    eprint = "2502.14951",
    archivePrefix = "arXiv",
    primaryClass = "hep-th",
    reportNumber = "ACFI-T25-01",
    doi = "10.1007/JHEP10(2025)186",
    journal = "JHEP",
    volume = "10",
    pages = "186",
    year = "2025"
}

@article{Menet:2026zqj,
    author = "Menet, Vincent",
    title = "{Backreacted domain-walls in scale-separated AdS vacua}",
    eprint = "2612.07967",
    archivePrefix = "arXiv",
    primaryClass = "hep-th",
    month = "12",
    year = "2026"
}

@article{Compagnin:2026pwm,
    author = "Compagnin, Federico and MacFadden, Nate and McAllister, Liam and Moritz, Jakob and Nally, Richard and Schachner, Andreas",
    title = "{A Landscape from a Polytope: One Million Candidate de Sitter Vacua}",
    eprint = "2612.06295",
    archivePrefix = "arXiv",
    primaryClass = "hep-th",
    reportNumber = "MIT-CTP/6157",
    month = "12",
    year = "2026"
}

@article{Alvarez-Garcia:2026swr,
    author = "{\'A}lvarez-Garc{\'\i}a, Rafael and Basile, Ivano and Chen, Shi and Vafa, Cumrun",
    title = "{Scale-separated quasi-dS and the Swampland}",
    eprint = "2611.10116",
    archivePrefix = "arXiv",
    primaryClass = "hep-th",
    month = "11",
    year = "2026"
}

@article{Halverson:2026vru,
    author = "Halverson, James and Khoury, Justin and Long, Cody",
    title = "{Small Vacuum Energy and Tunneling in a Modified Bousso-Polchinski Model}",
    eprint = "2605.05357",
    archivePrefix = "arXiv",
    primaryClass = "hep-th",
    month = "5",
    year = "2026"
}

@article{Aparici:2026qme,
    author = "Aparici, Miquel and Basile, Ivano and Valeixo Bento, Bruno and Montero, Miguel",
    title = "{Scale-separated AdS vacua on Riemann-Flat Manifolds}",
    eprint = "2610.27058",
    archivePrefix = "arXiv",
    primaryClass = "hep-th",
    reportNumber = "IFT-26-148, CERN-TH-2026-258",
    month = "10",
    year = "2026"
}

@article{Banks:1993en,
    author = "Banks, Tom and Kaplan, David B. and Nelson, Ann E.",
    title = "{Cosmological implications of dynamical supersymmetry breaking}",
    eprint = "hep-ph/9308292",
    archivePrefix = "arXiv",
    reportNumber = "UCSD-PTH-93-26, RU-37",
    doi = "10.1103/PhysRevD.49.779",
    journal = "Phys. Rev. D",
    volume = "49",
    pages = "779--787",
    year = "1994"
}

@article{deCarlos:1993wie,
    author = "de Carlos, B. and Casas, J. A. and Quevedo, F. and Roulet, E.",
    title = "{Model independent properties and cosmological implications of the dilaton and moduli sectors of 4-d strings}",
    eprint = "hep-ph/9308325",
    archivePrefix = "arXiv",
    reportNumber = "CERN-TH-6958-93, NEIP-93-006, IEM-FT-75-93",
    doi = "10.1016/0370-2693(93)91538-X",
    journal = "Phys. Lett. B",
    volume = "318",
    pages = "447--456",
    year = "1993"
}

@inproceedings{Moura:2021lean,
  author    = "de Moura, Leonardo and Ullrich, Sebastian",
  title     = "{The Lean 4 Theorem Prover and Programming Language}",
  booktitle = "{Automated Deduction -- CADE 28}",
  series    = "Lecture Notes in Computer Science",
  volume    = "12699",
  pages     = "625--635",
  publisher = "Springer",
  year      = "2021",
  doi       = "10.1007/978-3-030-79876-5_37"
}

@inproceedings{mathlib:2020,
  author    = "{The mathlib Community}",
  title     = "{The Lean mathematical library}",
  booktitle = "{Proceedings of the 9th ACM SIGPLAN International Conference on Certified Programs and Proofs}",
  pages     = "367--381",
  publisher = "ACM",
  year      = "2020",
  doi       = "10.1145/3372885.3373824",
  eprint    = "1910.09336"
}

@article{Johansson:2017arb,
  author  = "Johansson, Fredrik",
  title   = "{Arb: efficient arbitrary-precision midpoint-radius interval arithmetic}",
  journal = "IEEE Trans. Comput.",
  volume  = "66",
  pages   = "1281--1292",
  year    = "2017",
  doi     = "10.1109/TC.2017.2690633",
  eprint  = "1611.02831"
}

@article{Feehan:2019loj,
  author  = "Feehan, Paul M. N.",
  title   = "{Resolution of singularities and geometric proofs of the {\L}ojasiewicz inequalities}",
  journal = "Geom. Topol.",
  volume  = "23",
  pages   = "3273--3313",
  year    = "2019",
  doi     = "10.2140/gt.2019.23.3273",
  eprint  = "1708.09775"
}

@article{Hitchin:1986vp,
    author = "Hitchin, Nigel J.",
    title = "{The Selfduality equations on a Riemann surface}",
    doi = "10.1112/plms/s3-55.1.59",
    journal = "Proc. Lond. Math. Soc.",
    volume = "55",
    pages = "59--131",
    year = "1987"
}

@article{Witten:1985bt,
    author = "Witten, Edward",
    title = "{Topological Tools in Ten-dimensional Physics}",
    reportNumber = "PRINT-86-0089 (PRINCETON)",
    doi = "10.1142/S0217751X86000034",
    journal = "Int. J. Mod. Phys. A",
    volume = "1",
    pages = "39",
    year = "1986"
}

@article{Bachas:1995ik,
    author = "Bachas, C.",
    title = "{A Way to break supersymmetry}",
    eprint = "hep-th/9503030",
    archivePrefix = "arXiv",
    reportNumber = "CPTH-R349-0395, CPTH-RR349-0395, CPTH-RR.349.0395",
    month = "3",
    year = "1995"
}

@article{Burgess:2008az,
    author = "Burgess, C. P. and Parameswaran, S. L. and Zavala, I.",
    title = "{The Fate of Unstable Gauge Flux Compactifications}",
    eprint = "0812.3902",
    archivePrefix = "arXiv",
    primaryClass = "hep-th",
    reportNumber = "DESY-08-200",
    doi = "10.1088/1126-6708/2009/05/008",
    journal = "JHEP",
    volume = "05",
    pages = "008",
    year = "2009"
}

@article{Sen:1998tt,
    author = "Sen, Ashoke",
    title = "{SO(32) spinors of type I and other solitons on brane - anti-brane pair}",
    eprint = "hep-th/9808141",
    archivePrefix = "arXiv",
    reportNumber = "MRI-PHY-P980858",
    doi = "10.1088/1126-6708/1998/09/023",
    journal = "JHEP",
    volume = "09",
    pages = "023",
    year = "1998"
}

@article{Sen:1998ex,
    author = "Sen, Ashoke",
    title = "{BPS D-branes on nonsupersymmetric cycles}",
    eprint = "hep-th/9812031",
    archivePrefix = "arXiv",
    reportNumber = "MRI-PHY-P981171",
    doi = "10.1088/1126-6708/1998/12/021",
    journal = "JHEP",
    volume = "12",
    pages = "021",
    year = "1998"
}

@article{DeWolfe:2005uu,
    author = "DeWolfe, Oliver and Giryavets, Alexander and Kachru, Shamit and Taylor, Washington",
    title = "{Type IIA moduli stabilization}",
    eprint = "hep-th/0505160",
    archivePrefix = "arXiv",
    reportNumber = "MIT-CTP-3640, PUPT-2161, SU-ITP-05-16, SLAC-PUB-11153",
    doi = "10.1088/1126-6708/2005/07/066",
    journal = "JHEP",
    volume = "07",
    pages = "066",
    year = "2005"
}

@article{Acharya:2006zw,
    author = "Acharya, Bobby Samir and Douglas, Michael R",
    title = "{A Finite landscape?}",
    eprint = "hep-th/0606212",
    archivePrefix = "arXiv",
    reportNumber = "IC-2006-42",
    month = "6",
    year = "2006"
}

@article{Hamada:2021yxy,
    author = "Hamada, Yuta and Montero, Miguel and Vafa, Cumrun and Valenzuela, Irene",
    title = "{Finiteness and the swampland}",
    eprint = "2111.00015",
    archivePrefix = "arXiv",
    primaryClass = "hep-th",
    doi = "10.1088/1751-8121/ac6404",
    journal = "J. Phys. A",
    volume = "55",
    number = "22",
    pages = "224005",
    year = "2022"
}

@article{Bakker:2023xkt,
    author = "Bakker, Benjamin and Grimm, Thomas W. and Schnell, Christian and Tsimerman, Jacob",
    title = "{Finiteness for self-dual classes in integral variations of Hodge structure}",
    eprint = "2112.06995",
    archivePrefix = "arXiv",
    primaryClass = "math.AG",
    reportNumber = "MPIM-Bonn-2022",
    doi = "10.46298/epiga.2023.specialvolumeinhonourofclairevoisin.9626",
    month = "5",
    year = "2023"
}

@article{Grimm:2023lrf,
    author = "Grimm, Thomas W. and Monnee, Jeroen",
    title = "{Finiteness theorems and counting conjectures for the flux landscape}",
    eprint = "2311.09295",
    archivePrefix = "arXiv",
    primaryClass = "hep-th",
    doi = "10.1007/JHEP08(2024)039",
    journal = "JHEP",
    volume = "08",
    pages = "039",
    year = "2024"
}

@article{ValeixoBento:2025qih,
    author = "Valeixo Bento, Bruno and Montero, Miguel",
    title = "{de Sitter no-go{\textquoteright}s for Riemann-flat manifolds and a link to semidefinite optimisation}",
    eprint = "2510.18945",
    archivePrefix = "arXiv",
    primaryClass = "hep-th",
    reportNumber = "IFT-25-115",
    doi = "10.1007/JHEP04(2026)097",
    journal = "JHEP",
    volume = "04",
    pages = "097",
    year = "2026"
}

@article{Bento:2025wuu,
    author = "Bento, Bruno Valeixo and Montero, Miguel",
    title = "{An M-theory dS maximum from Casimir energies on Riemann-flat manifolds}",
    eprint = "2507.02037",
    archivePrefix = "arXiv",
    primaryClass = "hep-th",
    reportNumber = "IFT-025-070",
    doi = "10.1007/JHEP01(2026)099",
    journal = "JHEP",
    volume = "01",
    pages = "099",
    year = "2026",
    note = "[Erratum: JHEP 07, 191 (2026)]"
}

@article{Aparici:2026wdm,
    author = "Aparici, Miquel and Valeixo Bento, Bruno and Montero, Miguel",
    title = "{A $dS_4$ maximum in M-theory from Casimir energies on Riemann-flat manifolds}",
    eprint = "2609.16169",
    archivePrefix = "arXiv",
    primaryClass = "hep-th",
    reportNumber = "CERN-TH-2026-227, IFT-26-129",
    month = "9",
    year = "2026"
}

@article{Aparici:2025kjj,
    author = "Aparici, Miquel and Basile, Ivano and Risso, Nicol{\`o}",
    title = "{Instabilities in scale-separated Casimir vacua}",
    eprint = "2507.17802",
    archivePrefix = "arXiv",
    primaryClass = "hep-th",
    doi = "10.1007/JHEP04(2026)018",
    journal = "JHEP",
    volume = "04",
    pages = "018",
    year = "2026"
}

@article{Hawking:1981fz,
    author = "Hawking, S. W. and Moss, I. G.",
    title = "{Supercooled Phase Transitions in the Very Early Universe}",
    reportNumber = "Print-82-0181 (CAMBRIDGE)",
    doi = "10.1016/0370-2693(82)90946-7",
    journal = "Phys. Lett. B",
    volume = "110",
    pages = "35--38",
    year = "1982"
}

@article{Martinez-Pedrera:2012teo,
    author = "Martinez-Pedrera, Danny and Mehta, Dhagash and Rummel, Markus and Westphal, Alexander",
    title = "{Finding all flux vacua in an explicit example}",
    eprint = "1212.4530",
    archivePrefix = "arXiv",
    primaryClass = "hep-th",
    reportNumber = "DESY-12-246",
    doi = "10.1007/JHEP06(2013)110",
    journal = "JHEP",
    volume = "06",
    pages = "110",
    year = "2013"
}

@article{Baykara:2025nnc,
    author = "Baykara, Zihni Kaan and Tomasiello, Alessandro and Vafa, Cumrun",
    title = "{Counting AdS vacua}",
    eprint = "2512.04151",
    archivePrefix = "arXiv",
    primaryClass = "hep-th",
    doi = "10.1007/JHEP08(2026)011",
    journal = "JHEP",
    volume = "08",
    pages = "011",
    year = "2026"
}

@article{Coleman:1977py,
    author = "Coleman, Sidney R.",
    title = "{The Fate of the False Vacuum. 1. Semiclassical Theory}",
    reportNumber = "HUTP-77-A004",
    doi = "10.1103/PhysRevD.15.2929",
    journal = "Phys. Rev. D",
    volume = "15",
    pages = "2929--2936",
    year = "1977",
    note = "[Erratum: Phys.Rev.D 16, 1248 (1977)]"
}

@article{Callan:1977pt,
    author = "Callan, Jr., Curtis G. and Coleman, Sidney R.",
    title = "{The Fate of the False Vacuum. 2. First Quantum Corrections}",
    reportNumber = "HUTP-77-A032",
    doi = "10.1103/PhysRevD.16.1762",
    journal = "Phys. Rev. D",
    volume = "16",
    pages = "1762--1768",
    year = "1977"
}

@article{Blanco-Pillado:2009lan,
    author = "Blanco-Pillado, Jose J. and Schwartz-Perlov, Delia and Vilenkin, Alexander",
    title = "{Quantum Tunneling in Flux Compactifications}",
    eprint = "0904.3106",
    archivePrefix = "arXiv",
    primaryClass = "hep-th",
    doi = "10.1088/1475-7516/2009/12/006",
    journal = "JCAP",
    volume = "12",
    pages = "006",
    year = "2009"
}

@article{Blanco-Pillado:2010xww,
    author = "Blanco-Pillado, Jose J. and Shlaer, Benjamin",
    title = "{Bubbles of Nothing in Flux Compactifications}",
    eprint = "1002.4408",
    archivePrefix = "arXiv",
    primaryClass = "hep-th",
    doi = "10.1103/PhysRevD.82.086015",
    journal = "Phys. Rev. D",
    volume = "82",
    pages = "086015",
    year = "2010"
}

@article{deAlwis:2013gka,
    author = "de Alwis, S. and Gupta, Rajesh and Hatefi, E. and Quevedo, F.",
    title = "{Stability, Tunneling and Flux Changing de Sitter Transitions in the Large Volume String Scenario}",
    eprint = "1308.1222",
    archivePrefix = "arXiv",
    primaryClass = "hep-th",
    reportNumber = "DAMTP-2013-42",
    doi = "10.1007/JHEP11(2013)179",
    journal = "JHEP",
    volume = "11",
    pages = "179",
    year = "2013"
}

@article{Draper:2023ulp,
    author = "Draper, Patrick and Lillard, Benjamin and Skye, Carissa",
    title = "{Neutralizing topological obstructions to bubbles of nothing}",
    eprint = "2305.17838",
    archivePrefix = "arXiv",
    primaryClass = "hep-th",
    doi = "10.1007/JHEP10(2023)049",
    journal = "JHEP",
    volume = "10",
    pages = "049",
    year = "2023"
}

@article{Bierstone:1988,
  author  = {Bierstone, Edward and Milman, Pierre D.},
  title   = {{Semianalytic and subanalytic sets}},
  journal = {Publ. Math. IHES},
  volume  = {67},
  pages   = {5},
  year    = {1988},
  doi     = {10.1007/BF02699126}
}

@article{Kachru:2003aw,
    author = "Kachru, Shamit and Kallosh, Renata and Linde, Andrei D. and Trivedi, Sandip P.",
    title = "{De Sitter vacua in string theory}",
    eprint = "hep-th/0301240",
    archivePrefix = "arXiv",
    reportNumber = "SLAC-PUB-9630, SU-ITP-03-01, TIFR-TH-03-03",
    doi = "10.1103/PhysRevD.68.046005",
    journal = "Phys. Rev. D",
    volume = "68",
    pages = "046005",
    year = "2003"
}

@article{Silverstein:2007ac,
    author = "Silverstein, Eva",
    title = "{Simple de Sitter Solutions}",
    eprint = "0712.1196",
    archivePrefix = "arXiv",
    primaryClass = "hep-th",
    reportNumber = "SLAC-PUB-13016, SITP-07-20",
    doi = "10.1103/PhysRevD.77.106006",
    journal = "Phys. Rev. D",
    volume = "77",
    pages = "106006",
    year = "2008"
}

@article{DeLuca:2021pej,
    author = "De Luca, G. Bruno and Silverstein, Eva and Torroba, Gonzalo",
    title = "{Hyperbolic compactification of M-theory and de Sitter quantum gravity}",
    eprint = "2104.13380",
    archivePrefix = "arXiv",
    primaryClass = "hep-th",
    doi = "10.21468/SciPostPhys.12.3.083",
    journal = "SciPost Phys.",
    volume = "12",
    number = "3",
    pages = "083",
    year = "2022"
}

@article{McAllister:2024lnt,
    author = "McAllister, Liam and Moritz, Jakob and Nally, Richard and Schachner, Andreas",
    title = "{Candidate de Sitter vacua}",
    eprint = "2406.13751",
    archivePrefix = "arXiv",
    primaryClass = "hep-th",
    reportNumber = "CERN-TH-2024-090",
    doi = "10.1103/PhysRevD.111.086015",
    journal = "Phys. Rev. D",
    volume = "111",
    number = "8",
    pages = "086015",
    year = "2025"
}

@article{Dasgupta:1995zm,
    author = "Dasgupta, Keshav and Mukhi, Sunil",
    title = "{Orbifolds of M theory}",
    eprint = "hep-th/9512196",
    archivePrefix = "arXiv",
    reportNumber = "TIFR-TH-95-64",
    doi = "10.1016/0550-3213(96)00070-3",
    journal = "Nucl. Phys. B",
    volume = "465",
    pages = "399--412",
    year = "1996"
}

@article{Witten:1995em,
    author = "Witten, Edward",
    title = "{Five-branes and M-theory on an orbifold}",
    eprint = "hep-th/9512219",
    archivePrefix = "arXiv",
    reportNumber = "IASSNS-HEP-96-01",
    doi = "10.1016/0550-3213(96)00032-6",
    journal = "Nucl. Phys. B",
    volume = "463",
    pages = "383--397",
    year = "1996"
}

@article{Buchmuller:2020nnl,
    author = "Buchmuller, Wilfried and Dudas, Emilian and Tatsuta, Yoshiyuki",
    title = "{Tachyon condensation in magnetic compactifications}",
    eprint = "2010.10891",
    archivePrefix = "arXiv",
    primaryClass = "hep-th",
    reportNumber = "CPHT-RR066.092020, DESY-20-163",
    doi = "10.1007/JHEP03(2021)070",
    journal = "JHEP",
    volume = "03",
    pages = "070",
    year = "2021"
}

@article{Marchesano:2014mla,
    author = "Marchesano, Fernando and Shiu, Gary and Uranga, Angel M.",
    title = "{F-term Axion Monodromy Inflation}",
    eprint = "1404.3040",
    archivePrefix = "arXiv",
    primaryClass = "hep-th",
    reportNumber = "IFT-UAM-CSIC-14-032, MAD-TH-04-01",
    doi = "10.1007/JHEP09(2014)184",
    journal = "JHEP",
    volume = "09",
    pages = "184",
    year = "2014"
}

@article{Brown:2013fba,
    author = "Brown, Adam R. and Dahlen, Alex and Masoumi, Ali",
    title = "{Compactifying de Sitter space naturally selects a small cosmological constant}",
    eprint = "1311.2586",
    archivePrefix = "arXiv",
    primaryClass = "hep-th",
    doi = "10.1103/PhysRevD.90.124048",
    journal = "Phys. Rev. D",
    volume = "90",
    number = "12",
    pages = "124048",
    year = "2014"
}

@article{Alfaro:2006is,
    author = "Alfaro, J. and Broncano, A. and Gavela, M. B. and Rigolin, S. and Salvatori, M.",
    title = "{Phenomenology of symmetry breaking from extra dimensions}",
    eprint = "hep-ph/0606070",
    archivePrefix = "arXiv",
    reportNumber = "FTUAM-06-6, IFT-UAM-CSIC-06-24, MPP-2006-49",
    doi = "10.1088/1126-6708/2007/01/005",
    journal = "JHEP",
    volume = "01",
    pages = "005",
    year = "2007"
}

\end{document}